\documentclass[aps,reprint,showpacs,prd,superscriptaddress]{revtex4-2}
\usepackage[pdfborder={0 0 0},colorlinks=true,linkcolor=blue,citecolor=blue %
,filecolor=blue,urlcolor=blue,breaklinks=true]{hyperref}
\usepackage{amsfonts}
\usepackage{amsmath}
\usepackage{amssymb}
\usepackage{graphicx}
\usepackage{dcolumn}
\usepackage{bm}
\usepackage{microtype}
\begin{document}

\title{Global massive-scalar spectroscopy of Einstein--Skyrme black holes: quasinormal modes, quasi-resonances, and quasibound states}
\author{Danilo S. Ferreira}
\affiliation{Programa de P\'{o}s-gradua\c{c}\~{a}o em F\'{i}sica, Universidade Federal do Maranh\~{a}o, Campus Universit\'{a}rio do Bacanga, 65080-805, S\~{a}o Lu\'{\i}s, Maranh\~{a}o, Brazil}
\author{Luis B. Castro}\email[ ]{lrb.castro@ufma.br}
\affiliation{Programa de P\'{o}s-gradua\c{c}\~{a}o em F\'{i}sica, Universidade Federal do Maranh\~{a}o, Campus Universit\'{a}rio do Bacanga, 65080-805, S\~{a}o Lu\'{\i}s, Maranh\~{a}o, Brazil}
\affiliation{Coordenaç\~{a}o do Curso de F\'{i}sica - Bacharelado, Universidade Federal do Maranh\~{a}o, Campus Universit\'{a}rio do Bacanga, 65080-805, S\~{a}o Lu\'{\i}s, Maranh\~{a}o, Brazil}


\begin{abstract}
We investigate the massive-scalar spectrum of the static Einstein--Skyrme black hole using a global connection formulation based on the confluent-Heun radial equation and a Jaff\'e recurrence. A single spectral condition describes quasinormal modes (QNMs) and quasibound states (QBSs) on the appropriate analytic sheets. We trace several angular and overtone QNM families to quasi-resonant endpoints and find a mode-dependent ordering of the corresponding critical masses. The global formulation remains numerically stable deep into the weak-damping regime and on both sides of the massive-field threshold, where standard WKB treatments lose accuracy and continued-fraction calculations without asymptotic remainder acceleration become increasingly difficult to converge. The quasibound spectrum forms overtone towers with strongly suppressed damping at increasing angular momentum, producing extremely long-lived states. Across the physical Skyrme-parameter domain, the quasi-resonant critical mass decreases systematically while the damping of a representative QBS increases, with its lifetime varying by a factor of about $53$. Finally, complete Heun polynomiality is shown to be sufficient but not necessary for the QBS condition and therefore does not provide the general quantization rule.
\end{abstract}

\maketitle

\section{Introduction}
\label{sec:introduction}

Black-hole perturbation spectra provide a natural probe of the response of curved spacetimes to external fields. Quasinormal modes (QNMs), defined by ingoing behavior at the event horizon and outgoing behavior at infinity, encode the characteristic dissipative ringing of the system and have become a standard tool in black-hole physics \cite{CQG26:163001:2009,RMP83:793:2011}. When the perturbing field is massive, the asymptotic dispersion relation introduces an additional scale and the spectral structure becomes richer. Along radiative branches the damping can decrease dramatically as the field mass is increased, leading to quasi-resonant modes with very long lifetimes \cite{CQG21:3973:2004,PLB609:377:2005}. On the bound side of the same massive-field problem, exponentially localized quasibound states (QBSs) form discrete towers whose weakly damped members can persist for very long times \cite{PRD89:083006:2014}. These two long-lived sectors make massive-field spectroscopy a particularly sensitive setting in which to examine how boundary conditions, asymptotic structure, and background parameters enter the spectral problem.

QNMs and QBSs are nevertheless usually presented through different conditions at spatial infinity: an outgoing radiative channel, analytically continued when the massive threshold is crossed, for the former and a decaying exponential channel for the latter. That distinction is physically essential, but treating the two sectors through separate quantization prescriptions can obscure their common origin as horizon-to-infinity connection problems for the same radial differential equation. A formulation based directly on the connection between the horizon-selected solution and the two asymptotic channels offers a way to keep the physical distinction while exposing the common spectral structure. This viewpoint is especially useful in the quasi-resonant and threshold regimes, where the imaginary part of the frequency can become very small and the asymptotic selection becomes numerically delicate. For massive fields in asymptotically flat spacetimes, standard WKB treatments can lose accuracy as the effective-potential turning-point structure departs from the usual two-turning-point setting \cite{EPJC85:924:2025}, while straightforward continued-fraction truncations become increasingly sensitive to the large-order remainder in the weak-damping regime and require additional asymptotic convergence control \cite{PRSLA402:285:1985,PRD47:5253:1993,EPJC85:924:2025,PRD114:065020:2026}.

The exact static and spherically symmetric Einstein--Skyrme black hole provides a useful arena for such a global analysis. The solution contains the two physical Skyrme couplings through a solid-angle-deficit contribution and a charge-like $r^{-2}$ term, so that the matter sector modifies both the asymptotic normalization and the horizon structure \cite{PRD87:084049:2013,EPJC78:659:2018}. More broadly, studies of black holes in nontrivial external backgrounds illustrate how strongly wave and optical observables can respond to changes in the surrounding geometry. Magnetized black holes provide representative examples: scalar QNMs are shifted by an external magnetic field \cite{PLB659:375:2008}, massive charged fields exhibit modified QNM, scattering, Hawking-radiation, and QBS behavior \cite{PRD83:024031:2011,EPJC83:75:2023}, while strong magnetic fields can qualitatively reshape light rings, lensing, and shadows \cite{PRD104:044018:2021}. Such results motivate resolving how the physical parameters of the Einstein--Skyrme background control both radiative and bound spectral observables rather than characterizing the geometry through a single mode or a single parameter point.

Recent work has begun to explore the perturbative spectrum of the Einstein--Skyrme geometry. Massless-field QNMs and related transmission properties have been studied with WKB, Pad\'e-improved, time-domain, and greybody-factor techniques \cite{AhmedAlBadawiSakalli2026,EPJC86:1080:2026}. For massive scalar fields, a confluent-Heun treatment has also been used to propose a quasibound spectrum from a local polynomial condition, with the radial parametrization subsequently corrected \cite{EPJC86:343:2026,EPJC86:701:2026}. Related work has also extended the Einstein--Skyrme quasibound-state problem to a cold, nonmagnetized plasma environment \cite{EPJC86:854:2026}. What remains missing is a global construction that treats QNMs and QBSs within the same horizon-to-infinity connection problem, tests that construction in the weak-damping quasi-resonant regime, follows the physical spectrum across the Skyrme parameter space, and determines explicitly how global spectral quantization is related to complete Heun polynomiality. These questions define the scope of the present work.

We develop that construction for a test massive scalar field on the nonextremal static Einstein--Skyrme black hole. The separated radial equation is reduced to confluent-Heun form, and a Jaff\'e-type expansion yields a three-term recurrence whose large-order branches determine the asymptotic connection amplitudes. Imposing the vanishing of the unwanted asymptotic channel on the appropriate analytic branch provides the spectral equation $C_+=0$ for both the radiative and bound problems while preserving their distinct boundary conditions. After validation against independent Schwarzschild and weak-field benchmarks, the construction is used to follow massive QNM families to their quasi-resonant endpoints, construct QBS towers, map representative spectral observables over the $(K,e)$ plane, and compare the global QBS spectrum with the complete two-condition criterion for Heun-polynomial termination.

The resulting spectra reveal distinct long-lived structures on the radiative and bound sheets, together with a systematic but sector-dependent response to the physical Skyrme parameters. The global analysis further shows that complete Heun polynomiality captures only a restricted subset of the physical quasibound spectrum rather than providing its general quantization condition.

The paper is organized as follows. Section~\ref{sec:scalar_problem} introduces the Einstein--Skyrme background and reduces the massive-scalar radial equation to confluent-Heun form. Section~\ref{sec:global_spectral_condition} develops the horizon-to-infinity connection problem using a Jaff\'e expansion and its associated three-term recurrence. Section~\ref{sec:benchmarks} then constructs the global spectral condition and validates it against independent benchmarks. Section~\ref{sec:massive_qnm_quasiresonances} analyzes the massive QNM spectrum and its quasi-resonant endpoints, while Sec.~\ref{sec:global_qbs_spectrum} studies the quasibound-state spectrum. Section~\ref{sec:global_vs_polynomiality} compares global spectral quantization with complete Heun polynomiality, and Sec.~\ref{sec:skyrme_parameter_atlas} examines the dependence of the spectral observables on the Skyrme parameters. Section~\ref{sec:discussion} discusses the physical and methodological implications of the results, and Sec.~\ref{sec:conclusions} summarizes the main conclusions.

\section{Massive scalar radial equation in Einstein--Skyrme spacetime}
\label{sec:scalar_problem}

We consider the exact static and spherically symmetric black-hole solution of the Einstein--Skyrme system in the vanishing-cosmological-constant sector \cite{PRD87:084049:2013}. We use units $G=c=\hbar=1$. In Schwarzschild-like coordinates, the line element is
\begin{equation}
 ds^2=-f(r)\,dt^2+\frac{dr^2}{f(r)}+r^2\left(d\theta^2+\sin^2\theta\,d\phi^2\right),
 \label{eq:es_metric}
\end{equation}
with the $\Lambda=0$ metric function \cite{EPJC78:659:2018}
\begin{equation}
 f(r)=1-8\pi K-\frac{2M}{r}+\frac{4\pi K\lambda}{r^2}.
 \label{eq:es_metric_function_Klambda}
\end{equation}
The Skyrme couplings are conventionally written as \cite{EPJC78:659:2018}
\begin{equation}
 K=\frac{F_\pi^2}{4},
 \qquad
 \lambda=\frac{4}{e^2F_\pi^2},
 \label{eq:skyrme_couplings}
\end{equation}
where $F_\pi$ is the pion decay constant and $e$ is the dimensionless Skyrme coupling. Equation~\eqref{eq:skyrme_couplings} gives $K\lambda=e^{-2}$. Introducing
\begin{equation}
 A\equiv1-8\pi K,
 \label{eq:A_def}
\end{equation}
we may therefore rewrite the metric function as
\begin{equation}
 f(r)=A-\frac{2M}{r}+\frac{4\pi}{e^2r^2}.
 \label{eq:es_metric_function}
\end{equation}
The constant $A$ fixes the asymptotic value of the metric function, $f(r)\to A$ as $r\to\infty$, while $e$ controls the coefficient of the $r^{-2}$ term. We assume $A>0$. The zeros of Eq.~\eqref{eq:es_metric_function} determine the two horizon radii,
\begin{equation}
 r_\pm=\frac{M\pm\sqrt{M^2-4\pi A/e^2}}{A}.
 \label{eq:horizons}
\end{equation}
The two roots satisfy
\begin{equation}
 r_++r_-=\frac{2M}{A},
 \qquad
 r_+r_-=\frac{4\pi}{Ae^2}.
 \label{eq:horizon_relations}
\end{equation}
Two distinct real horizons require a positive discriminant. We therefore restrict the analysis to the nonextremal sector
\begin{equation}
 M^2>\frac{4\pi A}{e^2}.
 \label{eq:nonextremal_condition}
\end{equation}
With these roots, the metric function factorizes according to
\begin{equation}
 \Delta(r)\equiv r^2 f(r)=A(r-r_+)(r-r_-).
 \label{eq:Delta_factorization}
\end{equation}

We now consider a minimally coupled scalar field of mass $\mu$, governed by
\begin{equation}
 (\Box-\mu^2)\Phi=0.
 \label{eq:kg_massive}
\end{equation}
With the time dependence $e^{-i\omega t}$, spherical symmetry allows the separation
\begin{equation}
 \Phi(t,r,\theta,\phi)
 =e^{-i\omega t}R(r)Y_{\ell m}(\theta,\phi).
 \label{eq:scalar_separation}
\end{equation}
The angular equation gives the usual eigenvalue $\ell(\ell+1)$, while the radial function satisfies
\begin{equation}
 \frac{d}{dr}\!\left(\Delta\frac{dR}{dr}\right)
 +\left[
 \frac{\omega^2r^4}{\Delta}
 -\mu^2r^2
 -\ell(\ell+1)
 \right]R=0.
 \label{eq:radial_dimensional_es}
\end{equation}
The outer horizon provides a natural radial scale for the exterior problem. We therefore set
\begin{equation}
 x=\frac{r}{r_+},
 \qquad
 \rho=\frac{r_-}{r_+},
 \qquad
 d=1-\rho,
 \label{eq:dimensionless_radius}
\end{equation}
so that the event horizon is fixed at $x=1$, whereas $0\leq\rho<1$ locates the inner horizon relative to it. We also introduce
\begin{equation}
 \Omega=\frac{\omega r_+}{A},
 \qquad
 U=\frac{\mu r_+}{\sqrt{A}},
 \qquad
 \mathcal{L}=\frac{\ell(\ell+1)}{A}.
 \label{eq:dimensionless_parameters_es}
\end{equation}
In these variables, Eq.~\eqref{eq:radial_dimensional_es} becomes
\begin{align}
 \frac{d}{dx}\!\left[(x-1)(x-\rho)\frac{dR}{dx}\right]
 &+\left[
 \frac{\Omega^2x^4}{(x-1)(x-\rho)}
 \right.\nonumber\\
 &\left.\hspace{2.0em}-U^2x^2-\mathcal{L}
 \right]R=0.
 \label{eq:radial_dimensionless_es}
\end{align}
Writing the equation in normal form makes its singularity structure explicit:
\begin{align}
 R''
 &+\left(\frac{1}{x-1}+\frac{1}{x-\rho}\right)R'
 \nonumber\\
 &+\left[
 \frac{\Omega^2x^4}{(x-1)^2(x-\rho)^2}
 -\frac{U^2x^2+\mathcal{L}}{(x-1)(x-\rho)}
 \right]R=0.
 \label{eq:radial_normal_es}
\end{align}
Thus $x=\rho$ and $x=1$ are regular singular points, whereas $x=\infty$ is a rank-one irregular singular point when $U^2\neq\Omega^2$. The physical exterior is $x\geq1$; the second regular singular point, $x=\rho<1$, lies behind the event horizon and is not an endpoint of the exterior radial problem.

Because the two finite singular points occur at $x=\rho$ and $x=1$, an affine transformation places them at the standard positions $0$ and $1$,
\begin{equation}
 \xi=\frac{x-\rho}{1-\rho}=\frac{x-\rho}{d}.
 \label{eq:xi_def}
\end{equation}
The inner and outer horizons are then at $\xi=0$ and $\xi=1$, respectively, while spatial infinity remains at $\xi=\infty$. Using $x=\rho+d\xi$, Eq.~\eqref{eq:radial_dimensionless_es} becomes
\begin{equation}
 \begin{aligned}
 \frac{d}{d\xi}\!\left[\xi(\xi-1)\frac{dR}{d\xi}\right]
 &+\Bigg[
 \frac{\Omega^2(\rho+d\xi)^4}{d^2\xi(\xi-1)}
 \\
 &\hspace{2.0em}-U^2(\rho+d\xi)^2-\mathcal{L}
 \Bigg]R=0.
 \end{aligned}
 \label{eq:radial_xi_es}
\end{equation}
The dominant local behaviors can now be determined directly from Eq.~\eqref{eq:radial_xi_es}. As $\xi\to\infty$, its normal form has the leading behavior
\begin{equation}
 R''+\frac{2}{\xi}R'
 +\left[d^2(\Omega^2-U^2)+O(\xi^{-1})\right]R=0.
 \label{eq:large_xi_leading_es}
\end{equation}
Taking $R\sim e^{S\xi}$ at leading order gives $S^2=d^2(U^2-\Omega^2)$. We therefore introduce
\begin{equation}
 h^2=U^2-\Omega^2,
 \qquad
 H=dh,
 \label{eq:h_H_conditions}
\end{equation}
so that $S=\pm H$.

The two finite regular singular points, $\xi=1$ and $\xi=0$, determine the corresponding Frobenius indices. At the outer horizon, $\xi=1$, taking $R\sim(\xi-1)^b$ gives the indicial equation $b^2+\Omega^2/d^2=0$. At the inner horizon, $\xi=0$, taking $R\sim\xi^c$ gives $c^2+\Omega^2\rho^4/d^2=0$. Hence
\begin{equation}
 b^2=-\frac{\Omega^2}{d^2},
 \qquad
 c^2=-\frac{\Omega^2\rho^4}{d^2}.
 \label{eq:b_c_conditions}
\end{equation}
The two outer-horizon indices are $b=\pm i\Omega/d$. For the time convention in Eq.~\eqref{eq:scalar_separation}, the ingoing index is
\begin{equation}
 b=-\frac{i\Omega}{d}.
 \label{eq:ingoing_b_es}
\end{equation}
Both signs of $c$ are admissible at this stage; they correspond to the two local indices associated with the inner regular singular point.

With the dominant exponential behavior and the two Frobenius indices determined, we factor them from the radial function as
\begin{equation}
 R(\xi)=e^{H\xi}\,\xi^c(\xi-1)^b y(\xi).
 \label{eq:radial_factorization_es}
\end{equation}
Substitution of Eq.~\eqref{eq:radial_factorization_es} into Eq.~\eqref{eq:radial_xi_es} gives the confluent-Heun equation (CHE) in the form \cite{JPA43:035203:2010,FRANK2010}
\begin{equation}
 y''+
 \left[
 \alpha+\frac{1-\mu_0}{\xi}+\frac{1-\mu_1}{\xi-1}
 \right]y'
 +\frac{\beta_0+\beta_1\xi}{\xi(\xi-1)}y=0,
 \label{eq:che_es}
\end{equation}
where
\begin{equation}
 \alpha=2dh,
 \qquad
 \mu_0=-2c,
 \qquad
 \mu_1=-2b,
 \label{eq:che_es_parameters_1}
\end{equation}
\begin{align}
 \beta_0={}&-\mathcal{L}-U^2\rho^2+2bc+b+c
 -dh(2c+1)
 \nonumber\\
 &+\frac{2\Omega^2\rho^3(\rho-2)}{d^2},
 \label{eq:che_es_beta0}
\end{align}
and
\begin{equation}
 \beta_1=\alpha\left(b+c+1+\frac{\chi}{2}\right),
 \label{eq:che_es_beta1}
\end{equation}
where $\chi\equiv(1+\rho)(2\Omega^2-U^2)/h$. The exponential scale of the irregular singularity is therefore fixed by $\alpha=2dh$, while $\mu_0$ and $\mu_1$ are determined by the two Frobenius indices. The remaining dependence on the frequency, scalar mass, angular momentum, and background parameters is contained in $\beta_0$ and $\beta_1$.

To determine the full large-$\xi$ form of the radial solutions, it is necessary to retain one order beyond the leading exponential balance used in Eq.~\eqref{eq:large_xi_leading_es}. Expanding the normal form of Eq.~\eqref{eq:radial_xi_es} through the first subleading order gives
\begin{equation}
 R''+\left[\frac{2}{\xi}+O(\xi^{-2})\right]R'
 +\left[-H^2+\frac{H\chi}{\xi}+O(\xi^{-2})\right]R=0.
 \label{eq:large_xi_subleading_es}
\end{equation}
The constant term reproduces the leading exponential behavior obtained from Eq.~\eqref{eq:large_xi_leading_es}, whereas the $1/\xi$ correction determines the algebraic factor that accompanies it. We therefore seek an asymptotic solution of the form
\begin{equation}
 R(\xi)\sim e^{S\xi}\xi^q,
 \qquad \xi\to\infty.
 \label{eq:large_xi_ansatz_es}
\end{equation}
For this ansatz, the logarithmic derivatives are
\begin{equation}
 \frac{R'}{R}=S+\frac{q}{\xi},
 \qquad
 \frac{R''}{R}=S^2+\frac{2Sq}{\xi}+O(\xi^{-2}).
 \label{eq:large_xi_logder_es}
\end{equation}
Substitution of Eqs.~\eqref{eq:large_xi_ansatz_es} and \eqref{eq:large_xi_logder_es} into Eq.~\eqref{eq:large_xi_subleading_es} allows the two asymptotic orders to be matched separately. At order $O(1)$ one obtains
\begin{equation}
 S^2-H^2=0,
 \qquad
 S=\pm H,
 \label{eq:large_xi_S_es}
\end{equation}
while the terms of order $O(\xi^{-1})$ give
\begin{equation}
 2S(q+1)+H\chi=0.
 \label{eq:large_xi_q_condition_es}
\end{equation}
For the branch $S=+H$, Eq.~\eqref{eq:large_xi_q_condition_es} gives $q=-1-\chi/2$, whereas the branch $S=-H$ gives $q=-1+\chi/2$. The two unit-leading asymptotic radial solutions can therefore be written as
\begin{equation}
 R^{(+)}_\infty(\xi)
 \sim e^{H\xi}\xi^{-1-\chi/2},
 \label{eq:asymptotic_plus_es}
\end{equation}
\begin{equation}
 R^{(-)}_\infty(\xi)
 \sim e^{-H\xi}\xi^{-1+\chi/2}.
 \label{eq:asymptotic_minus_es}
\end{equation}
The superscripts $(+)$ and $(-)$ refer only to the signs of the exponential factors $e^{\pm H\xi}$. When $h=0$, equivalently $U^2=\Omega^2$, the two exponential behaviors cease to be distinct and the generic large-$\xi$ expansion changes.

\section{Global confluent-Heun connection problem}
\label{sec:global_spectral_condition}

The local analysis of Sec.~\ref{sec:scalar_problem} fixes the ingoing behavior at the outer horizon and identifies the two independent radial channels at the irregular singular point at infinity. The remaining spectral problem is therefore a connection problem: the solution selected at the horizon must continue to infinity without acquiring the asymptotic channel excluded by the physical boundary condition. This connection condition can be implemented through the three-term recurrence associated with the confluent-Heun equation.

\subsection{Horizon-to-infinity connection problem}
\label{subsec:horizon_infinity_connection}

With the ingoing horizon index fixed in Eq.~\eqref{eq:ingoing_b_es}, let $y_{\rm H}(\xi)$ denote the solution of Eq.~\eqref{eq:che_es} that is analytic at $\xi=1$, normalized by $y_{\rm H}(1)=1$. At the rank-one irregular point at infinity, the canonical asymptotic solutions depend on the Stokes sector in which the limit is taken \cite{SIAM15:253:1984,CVTA34:145:1997}. For a fixed sector and $\alpha\neq0$, we choose a unit-leading pair
\begin{equation}
 Y_{\rm alg}(\xi)
 \sim \xi^{\sigma_1}\left[1+O(\!\xi^{-1})\right],
 \label{eq:Yalg_es}
\end{equation}
\begin{equation}
 Y_{\rm exp}(\xi)
 \sim e^{-\alpha\xi}\xi^{\sigma_2}
 \left[1+O(\!\xi^{-1})\right].
 \label{eq:Yexp_es}
\end{equation}
The label ``alg'' identifies the channel whose leading behavior is purely algebraic, whereas ``exp'' denotes the independent channel carrying the additional exponential factor $e^{-\alpha\xi}$.

The powers $\sigma_1$ and $\sigma_2$ follow directly from the large-$\xi$ balance of the CHE. Substituting $y\sim\xi^\sigma$ into Eq.~\eqref{eq:che_es}, the leading terms of order $\xi^{\sigma-1}$ give
\begin{equation}
 \alpha\sigma_1+\beta_1=0.
 \label{eq:sigma1_balance_es}
\end{equation}
For the exponential channel, the ansatz $y\sim e^{-\alpha\xi}\xi^\sigma$ instead gives
\begin{equation}
 -\alpha\left(\sigma_2+2-\mu_0-\mu_1\right)+\beta_1=0.
 \label{eq:sigma2_balance_es}
\end{equation}
Hence
\begin{equation}
 \sigma_1=-\frac{\beta_1}{\alpha},
 \qquad
 \sigma_2=\mu_0+\mu_1-2+\frac{\beta_1}{\alpha}.
 \label{eq:sigma12_es}
\end{equation}
Using Eqs.~\eqref{eq:che_es_parameters_1} and \eqref{eq:che_es_beta1}, these exponents become
\begin{equation}
 \sigma_1=-b-c-1-\frac{\chi}{2},
 \label{eq:sigma1_physical_es}
\end{equation}
\begin{equation}
 \sigma_2=-b-c-1+\frac{\chi}{2}.
 \label{eq:sigma2_physical_es}
\end{equation}
After restoring the prefactor in Eq.~\eqref{eq:radial_factorization_es}, $Y_{\rm alg}$ and $Y_{\rm exp}$ correspond to the radial channels $R_\infty^{(+)}$ and $R_\infty^{(-)}$ in Eqs.~\eqref{eq:asymptotic_plus_es} and \eqref{eq:asymptotic_minus_es}, respectively.

Because Eqs.~\eqref{eq:Yalg_es} and \eqref{eq:Yexp_es} form a canonical basis in the chosen Stokes sector, the horizon-normalized solution has the expansion
\begin{equation}
 y_{\rm H}(\xi)=\mathcal{A}(\Omega,h)Y_{\rm alg}(\xi)
 +\mathcal{B}(\Omega,h)Y_{\rm exp}(\xi).
 \label{eq:connection_decomposition_es}
\end{equation}
The coefficients $\mathcal{A}$ and $\mathcal{B}$ are the regular-to-irregular connection coefficients of the selected horizon solution. With the unit-leading normalization defined by Eqs.~\eqref{eq:asymptotic_plus_es} and \eqref{eq:asymptotic_minus_es}, $\mathcal{A}$ multiplies the radial channel $R_\infty^{(+)}$, while $\mathcal{B}$ multiplies $R_\infty^{(-)}$. Since the physical interpretation of these channels depends on the sheet of $h^2=U^2-\Omega^2$, $\mathcal{B}(\Omega,h)$ is the coefficient that must be followed into the spectral analysis. This is the reason for determining $\mathcal{B}$ directly rather than reconstructing the complete pair of connection coefficients.

The connection decomposition can be written directly for the original radial function. Multiplying Eq.~\eqref{eq:connection_decomposition_es} by the prefactor in Eq.~\eqref{eq:radial_factorization_es} restores the radial solution associated with $y_{\rm H}$, which we denote by $R_{\rm H}$. The same prefactor maps $Y_{\rm alg}$ and $Y_{\rm exp}$ onto the unit-leading radial channels $R_\infty^{(+)}$ and $R_\infty^{(-)}$, defined by Eqs.~\eqref{eq:asymptotic_plus_es} and \eqref{eq:asymptotic_minus_es}, respectively. Therefore Eq.~\eqref{eq:connection_decomposition_es} becomes
\begin{equation}
 R_{\rm H}(\xi)=\mathcal{A}(\Omega,h)R_\infty^{(+)}(\xi)
 +\mathcal{B}(\Omega,h)R_\infty^{(-)}(\xi).
 \label{eq:radial_connection_decomposition_es}
\end{equation}
Thus $R_{\rm H}$ is fixed by the ingoing horizon solution, whereas $R_\infty^{(+)}$ and $R_\infty^{(-)}$ are fixed by the two asymptotic normalizations already specified in Sec.~\ref{sec:scalar_problem}.

\subsection{Jaff\'e recurrence and global projection}
\label{subsec:jaffe_global_projection}

We now seek an algebraic representation of the same connection information in terms of the recurrence data of the horizon-regular CHE solution. For this purpose, introduce the Jaff\'e coordinate
\begin{equation}
 t=\frac{\xi-1}{\xi},
 \qquad
 \xi=\frac{1}{1-t},
 \label{eq:jaffe_coordinate_es}
\end{equation}
which maps the horizon to $t=0$ and infinity to $t=1$. The algebraic power of Eq.~\eqref{eq:Yalg_es} is removed by defining
\begin{equation}
 v(t)=\xi^{-\sigma_1}y_{\rm H}(\xi)
 =\sum_{k=0}^{\infty}d_k t^k.
 \label{eq:jaffe_series_es}
\end{equation}
Since $\xi=1$ at the expansion point and $y_{\rm H}(1)=1$, the series starts with $d_0=1$.

Substituting Eq.~\eqref{eq:jaffe_coordinate_es} and the factorization $y_{\rm H}=\xi^{\sigma_1}v$ into Eq.~\eqref{eq:che_es}, and using $\alpha\sigma_1+\beta_1=0$, gives
\begin{align}
 &t(1-t)^2v''
 +\Big[(1-\mu_1)
 +(\alpha+\mu_1+2\sigma_1-\mu_0-2)t
 \nonumber\\
 &\hspace{2.4em}
 +(1+\mu_0-2\sigma_1)t^2\Big]v'
 \nonumber\\
 &\quad+\Big[\beta_0-\alpha\sigma_1-\mu_1\sigma_1+\sigma_1
 +\sigma_1(\sigma_1-\mu_0)t\Big]v=0.
 \label{eq:transformed_v_equation_es}
\end{align}
Inserting the series in Eq.~\eqref{eq:jaffe_series_es} into Eq.~\eqref{eq:transformed_v_equation_es} yields the three-term recurrence
\begin{equation}
 (k+1)(k+1-\mu_1)d_{k+1}
 =\Phi_0(k)d_k+\Phi_1(k-1)d_{k-1},
 \label{eq:che_jaffe_recurrence_es}
\end{equation}
valid for $k\geq0$ with $d_{-1}=0$. The recurrence coefficients are
\begin{align}
 \Phi_0(k)={}&2k^2
 -k(\mu_1+2\sigma_1+\alpha-\mu_0)
 \nonumber\\
 &+\alpha\sigma_1-\beta_0+(\mu_1-1)\sigma_1,
 \label{eq:Phi0_es}
\end{align}
\begin{equation}
 \Phi_1(k)=-(k-\sigma_1)(k+\mu_0-\sigma_1).
 \label{eq:Phi1_es}
\end{equation}
Thus the horizon normalization and the canonical CHE parameters determine the sequence $\{d_k\}$ successively through a three-term recurrence.

The large-order behavior of this sequence carries the connection information at infinity. The Jaff\'e series is centered at the regular singular point $t=0$, whereas its large-order coefficients probe the endpoint $t=1$ associated with the irregular singularity. Using $\xi=(1-t)^{-1}$ in Eq.~\eqref{eq:connection_decomposition_es} together with Eqs.~\eqref{eq:Yalg_es} and \eqref{eq:Yexp_es}, the function defined in Eq.~\eqref{eq:jaffe_series_es} has, as $t\to1$, the asymptotic form
\begin{equation}
 v(t)\sim \mathcal{A}(\Omega,h)
 +\mathcal{B}(\Omega,h)e^{-\alpha/(1-t)}(1-t)^{-\chi}.
 \label{eq:v_near_irregular_es}
\end{equation}
Here $\sigma_2-\sigma_1=\chi$, as follows directly from Eqs.~\eqref{eq:sigma12_es} and \eqref{eq:che_es_beta1}. Thus $\mathcal{B}(\Omega,h)$ is the amplitude of the irregular exponential contribution at the compactified endpoint.

The same distinction is encoded in the large-order recurrence. Since Eq.~\eqref{eq:che_jaffe_recurrence_es} is a second-order recurrence, its large-$k$ solution space is spanned by two independent asymptotic branches, which we denote by $F_k^{(+)}$ and $F_k^{(-)}$. The horizon-generated sequence can therefore be decomposed as
\begin{equation}
 d_k\sim C_{+}(\Omega,h)F_k^{(+)}
 +C_{-}(\Omega,h)F_k^{(-)}.
 \label{eq:dk_decomposition_es}
\end{equation}
To determine these branches, we first retain the leading $O(k^2)$ terms of Eq.~\eqref{eq:che_jaffe_recurrence_es}. From Eqs.~\eqref{eq:Phi0_es} and \eqref{eq:Phi1_es},
\begin{equation}
 \begin{split}
  (k+1)(k+1-\mu_1)&=k^2+O(k),\\
  \Phi_0(k)&=2k^2+O(k),\\
  \Phi_1(k-1)&=-k^2+O(k).
 \end{split}
 \label{eq:leading_coefficients_es}
\end{equation}
The $O(k^2)$ part of Eq.~\eqref{eq:che_jaffe_recurrence_es} therefore gives
\begin{equation}
 F_{k+1}-2F_k+F_{k-1}=0.
 \label{eq:leading_large_order_recurrence_es}
\end{equation}
To obtain its characteristic equation, insert the geometric ansatz $F_k\sim\lambda^k$ into Eq.~\eqref{eq:leading_large_order_recurrence_es}. This gives
\begin{equation}
 \lambda^2-2\lambda+1=(\lambda-1)^2=0,
 \label{eq:characteristic_lambda_es}
\end{equation}
so that $\lambda=1$ is a double root. The ordinary geometric ansatz is therefore degenerate, and the two branches must be resolved by seeking a formal large-order solution of the form
\begin{equation}
 F_k=e^{\zeta\sqrt{k}}k^{\nu}
 \left[1+\frac{a_1}{\sqrt{k}}
 +\frac{a_2}{k}+O(k^{-3/2})\right].
 \label{eq:large_order_ansatz_es}
\end{equation}
Substituting Eq.~\eqref{eq:large_order_ansatz_es} into Eq.~\eqref{eq:che_jaffe_recurrence_es} and matching the first two nonvanishing orders in $k^{-1/2}$ gives
\begin{equation}
 \zeta^2+4\alpha=0,
 \qquad
 \nu=\frac{\mu_0+\mu_1}{2}-\sigma_1-\frac{7}{4}
 =\frac{\chi}{2}-\frac{3}{4}.
 \label{eq:r_nu_es}
\end{equation}
Introducing $s=\sqrt{-\alpha}$, so that $\zeta=\pm2s$, the two independent branches can be written as
\begin{equation}
 F_k^{(\pm)}=
 e^{\pm2s\sqrt{k}}k^{\nu}
 \left[1\pm\frac{a_1}{\sqrt{k}}
 +\frac{a_2}{k}+O(k^{-3/2})\right].
 \label{eq:Fpm_es}
\end{equation}
A continuous branch of $s$ is fixed in the chosen Stokes sector; reversing its sign simply interchanges the labels $F^{(+)}$ and $F^{(-)}$.

The first correction coefficient is
\begin{equation}
 a_1=
 \frac{48\beta_0-12\Sigma_{\mu}^2+24\Sigma_{\mu}
 -24\delta_{\mu}s^2+4s^4-9}{48s},
 \label{eq:a1_es}
\end{equation}
where $\Sigma_{\mu}=\mu_0+\mu_1$ and $\delta_{\mu}=\mu_1-\mu_0$. At the next order,
\begin{equation}
 a_2=\frac{a_1^2}{2}-\frac{Q}{64s^2},
 \label{eq:a2_es}
\end{equation}
with
\begin{align}
 Q={}&16\delta_{\mu}\Sigma_{\mu}s^2
 -16\delta_{\mu}\sigma_1s^2-24\delta_{\mu}s^2
 +4\Sigma_{\mu}^2
 \nonumber\\
 &+16\Sigma_{\mu}\sigma_1s^2-8\Sigma_{\mu}-16\beta_0
 +4s^4
 \nonumber\\
 &-32\sigma_1^2s^2-64\sigma_1s^2+3.
 \label{eq:Q_es}
\end{align}
The superscripts on $F_k^{(\pm)}$ refer only to the signs of the large-order exponentials in Eq.~\eqref{eq:Fpm_es}. To identify the branch associated with the irregular contribution, consider the second term on the right-hand side of Eq.~\eqref{eq:v_near_irregular_es}, $\mathcal{B}(\Omega,h)e^{-\alpha/(1-t)}(1-t)^{-\chi}$, and examine the large-$k$ behavior of its Taylor coefficients. For the factor $f(t)=e^{-\alpha/(1-t)}(1-t)^{-\chi}$, use the Cauchy coefficient formula $[t^k]f(t)=(2\pi i)^{-1}\oint f(t)t^{-k-1}\,dt$. Writing $z=1-t$, one has $t^{-k-1}=(1-z)^{-k-1}=\exp[-(k+1)\ln(1-z)]$. Since the relevant saddle region satisfies $z=O(k^{-1/2})$, $-(k+1)\ln(1-z)=kz+O(1)$, and the large-$k$ exponential factor is therefore
\begin{equation}
 \exp\!\left(-\frac{\alpha}{z}+kz+O(1)\right).
 \label{eq:cauchy_exponential_es}
\end{equation}
Writing the dominant exponent as $\Phi(z)=-\alpha/z+kz$, the saddle condition $\Phi'(z_\star)=0$ gives $z_\star=s/\sqrt{k}$, with $s^2=-\alpha$. At this saddle, $\Phi(z_\star)=2s\sqrt{k}$, which produces the factor $e^{2s\sqrt{k}}$. The algebraic factor from the second term of Eq.~\eqref{eq:v_near_irregular_es} behaves as $z_\star^{-\chi}=s^{-\chi}k^{\chi/2}$. Moreover, $\Phi''(z_\star)=2k^{3/2}/s$, so the Gaussian saddle factor is proportional to $k^{-3/4}$. Their product therefore gives
\begin{equation}
 \begin{split}
 [t^k]\!\left[e^{-\alpha/(1-t)}(1-t)^{-\chi}\right]
 &\sim \mathcal{N}(\alpha,\chi)e^{2s\sqrt{k}}\\
 &\hspace{-5em}\times k^{\chi/2-3/4}
 \left[1+O(k^{-1/2})\right],\hspace{5em}
 \end{split}
 \label{eq:irregular_coefficient_asymptotics_es}
\end{equation}
where $\mathcal{N}(\alpha,\chi)$ is a nonzero normalization factor. Since $\nu=\chi/2-3/4$, Eq.~\eqref{eq:irregular_coefficient_asymptotics_es} has the same large-order structure as $F_k^{(+)}$ in Eq.~\eqref{eq:Fpm_es}. Thus the irregular contribution in Eq.~\eqref{eq:v_near_irregular_es} generates
\begin{equation}
 d_k^{\rm irr}\sim
 \mathcal{B}(\Omega,h)\,\mathcal{N}(\alpha,\chi)F_k^{(+)},
 \label{eq:irregular_to_Fplus_es}
\end{equation}
which, upon comparison with Eq.~\eqref{eq:dk_decomposition_es}, gives
\begin{equation}
 C_+(\Omega,h)=\mathcal{N}(\alpha,\chi)\mathcal{B}(\Omega,h).
 \label{eq:Cplus_B_es}
\end{equation}
This coefficient correspondence is the recurrence form of the CHE connection relation \cite{SIAM15:253:1984,CVTA34:145:1997}.

The coefficient $C_+$ can be isolated directly from two consecutive large-order coefficients. Evaluating Eq.~\eqref{eq:dk_decomposition_es} at $k=N$ and $k=N+1$, and eliminating $C_-$, gives
\begin{equation}
 C_{+}^{(N)}(\Omega,h)=
 \frac{d_NF_{N+1}^{(-)}-d_{N+1}F_N^{(-)}}
 {F_N^{(+)}F_{N+1}^{(-)}-F_{N+1}^{(+)}F_N^{(-)}}.
 \label{eq:CplusN_es}
\end{equation}
The denominator is the discrete Wronskian of the two independent asymptotic recurrence branches. Moving the projection deeper into the large-order regime gives the connection coefficient
\begin{equation}
 C_{+}(\Omega,h)=\lim_{N\to\infty}C_{+}^{(N)}(\Omega,h).
 \label{eq:Cplus_limit_es}
\end{equation}
Equation~\eqref{eq:Cplus_B_es} identifies the large-order amplitude $C_+(\Omega,h)$ with the connection coefficient $\mathcal{B}(\Omega,h)$, up to the nonzero normalization factor $\mathcal{N}(\alpha,\chi)$. Equations~\eqref{eq:CplusN_es} and \eqref{eq:Cplus_limit_es} then provide a direct way of extracting this amplitude from the recurrence generated by the horizon solution. The horizon-to-infinity connection coefficient $\mathcal{B}$ is therefore encoded in the large-order behavior of the recurrence without reconstructing the full connection data.

\subsection{Relation to the minimal-solution continued fraction}
\label{subsec:minimal_solution_cf}

The connection-coefficient condition can also be related directly to the continued-fraction formulation of the same three-term recurrence. In a sector where the two large-order branches in Eq.~\eqref{eq:Fpm_es} are asymptotically separated and $\operatorname{Re}s>0$, $F_k^{(+)}$ and $F_k^{(-)}$ are the dominant and minimal branches, respectively. Hence the condition $C_+=0$ removes the dominant contribution in Eq.~\eqref{eq:dk_decomposition_es} and requires the horizon-generated sequence $\{d_k\}$ to approach the minimal solution. By Pincherle's theorem, this is the same spectral condition encoded by Leaver's continued fraction~\cite{PRSLA402:285:1985}.

The equivalence can be made explicit at finite projection order. From Eq.~\eqref{eq:CplusN_es}, $C_+^{(N)}=0$ is equivalent to
\begin{equation}
 d_NF_{N+1}^{(-)}-d_{N+1}F_N^{(-)}=0,
 \label{eq:finite_projection_match_es}
\end{equation}
or
\begin{equation}
 \frac{d_{N+1}}{d_N}=\frac{F_{N+1}^{(-)}}{F_N^{(-)}}.
 \label{eq:minimal_ratio_match_es}
\end{equation}
Thus the direct projection matches the horizon-generated recurrence to the asymptotic minimal-branch ratio at the cutoff. If the same ratio is supplied as the asymptotic remainder of a backward continued fraction, the finite-order continued-fraction construction reproduces the projection condition. This is the type of large-order information introduced through asymptotic remainder acceleration in the Nollert improvement~\cite{PRD47:5253:1993}.

This equivalence also clarifies the weak-damping limit. From Eq.~\eqref{eq:Fpm_es}, the magnitude separation of the two large-order branches behaves as
\begin{equation}
 \left|\frac{F_k^{(+)}}{F_k^{(-)}}\right|\sim \exp\!\left[4\,\operatorname{Re}(s)\sqrt{k}\right].
 \label{eq:branch_magnitude_separation_es}
\end{equation}
For $\operatorname{Re}(s)>0$ the ratio grows exponentially with $\sqrt{k}$, whereas as $\operatorname{Re}(s)\to0$ its leading magnitude tends to unity and the dominant/minimal separation is lost. Both the direct projection and an asymptotically improved continued fraction therefore inherit the same underlying large-order degeneracy. The quasi-resonant endpoint is consequently approached by continuation rather than evaluated directly at the limit where the dominant/minimal distinction is lost.

\section{Unified spectral sectors and benchmarks}
\label{sec:benchmarks}

\subsection{Unified quasinormal-mode and quasibound-state sectors}
\label{subsec:unified_spectral_sectors}

The relation established in Sec.~\ref{sec:global_spectral_condition} becomes a spectral condition once the physical boundary condition at infinity is imposed. From the connection formula~\eqref{eq:radial_connection_decomposition_es}, the horizon-selected solution is a linear combination of $R_\infty^{(+)}$ and $R_\infty^{(-)}$, with coefficients $\mathcal{A}(\Omega,h)$ and $\mathcal{B}(\Omega,h)$, respectively. In the radiative and bound-state sectors, $R_\infty^{(-)}$ is the channel excluded by the physical boundary condition: it is incoming on the radiative sheet and growing on the bound sheet. Its coefficient must therefore vanish, $\mathcal{B}(\Omega,h)=0$. Since Eq.~\eqref{eq:Cplus_B_es} gives $C_+(\Omega,h)=\mathcal{N}(\alpha,\chi)\mathcal{B}(\Omega,h)$, with $\mathcal{N}(\alpha,\chi)\neq0$, the physical connection condition is equivalently
\begin{equation}
 C_{+}(\Omega,h)=0.
 \label{eq:global_spectral_condition_es}
\end{equation}

For quasinormal modes, we introduce the asymptotic momentum $p$ on the radiative sheet through $p^2=\Omega^2-U^2$. On this sheet we choose $h=+ip$, with $p>0$ for real $|\Omega|>U$. The QNM condition is therefore the radiative-sheet specialization of Eq.~\eqref{eq:global_spectral_condition_es},
\begin{equation}
 C_{+}(\Omega,+ip)=0.
 \label{eq:qnm_Cplus_es}
\end{equation}

For quasibound states, we introduce $\kappa$ on the bound sheet through $\kappa^2=U^2-\Omega^2$. On this sheet we choose $h=-\kappa$, with $\kappa>0$ for real $|\Omega|<U$. The QBS condition is therefore the bound-sheet specialization of Eq.~\eqref{eq:global_spectral_condition_es},
\begin{equation}
 C_{+}(\Omega,-\kappa)=0.
 \label{eq:qbs_Cplus_es}
\end{equation}

The QNM and QBS sectors therefore differ in the analytic continuation used to select $h$ and in the physical interpretation of the two asymptotic radial channels, while the global spectral equation itself remains $C_+=0$. The generic construction assumes $h\neq0$; the degenerate threshold identified at the end of Sec.~\ref{sec:scalar_problem} is reached by continuation rather than by the large-order expansion used in Sec.~\ref{sec:global_spectral_condition}.

\subsection{QNM benchmarks}
\label{subsec:qnm_benchmarks}

We first test the radiative-sheet condition in Eq.~\eqref{eq:qnm_Cplus_es} in the Schwarzschild limit $K=0$, $e\to\infty$. In this limit $A=1$ and the coefficient $4\pi/e^2$ of the $r^{-2}$ term in Eq.~\eqref{eq:es_metric_function} vanishes, while $r_+=2M$, $\Omega=2M\omega$, and $U=2M\mu$. A first comparison is provided by the continued-fraction results of Wu and Xu~\cite{EPJC75:391:2015}. Their weak-field Ernst radial equation for a massless scalar is algebraically identical to the massive-scalar Schwarzschild radial equation after the effective-mass identification $M\mu=2B_{\rm WX}|m|$ for $M=1$. Hence $U^2=16B_{\rm WX}^2m^2$, while their frequencies are converted through $\Omega=2\omega$. Representative values are shown in Table~\ref{tab:qnm_benchmark_es}. The complete set of 18 published points was also checked; the largest absolute difference is $1.23\times10^{-6}$ in $\Omega$, consistent with the six-decimal precision of the published frequencies.

\begin{table}[!ht]
\centering
\caption{Representative QNM benchmark against Table~1 of Wu and Xu~\cite{EPJC75:391:2015}. Their frequencies have been converted to the present convention through $\Omega=2\omega$, and $U^2=16B_{\rm WX}^2m^2$.}
\label{tab:qnm_benchmark_es}
\small
\setlength{\tabcolsep}{1.2pt}
\begin{tabular}{cccccc}
\hline
$(\ell,m)$ & $B_{\rm WX}$ & $U^2$ & component & $\Omega$ (this work) & $2\omega$ \cite{EPJC75:391:2015} \\
\hline
$(1,1)$ & 0.005 & 0.0004 & $\operatorname{Re}\Omega$ & $0.585961677$ & $0.585962$ \\
        &       &        & $-\operatorname{Im}\Omega$ & $0.195266311$ & $0.195266$ \\
$(1,1)$ & 0.050 & 0.0400 & $\operatorname{Re}\Omega$ & $0.594831322$ & $0.594832$ \\
        &       &        & $-\operatorname{Im}\Omega$ & $0.189914147$ & $0.189914$ \\
$(1,1)$ & 0.125 & 0.2500 & $\operatorname{Re}\Omega$ & $0.642397033$ & $0.642398$ \\
        &       &        & $-\operatorname{Im}\Omega$ & $0.160079241$ & $0.160080$ \\
$(2,1)$ & 0.005 & 0.0004 & $\operatorname{Re}\Omega$ & $0.967350872$ & $0.967350$ \\
        &       &        & $-\operatorname{Im}\Omega$ & $0.193495920$ & $0.193496$ \\
$(2,1)$ & 0.050 & 0.0400 & $\operatorname{Re}\Omega$ & $0.973607504$ & $0.973608$ \\
        &       &        & $-\operatorname{Im}\Omega$ & $0.191349163$ & $0.191350$ \\
$(2,1)$ & 0.125 & 0.2500 & $\operatorname{Re}\Omega$ & $1.007024342$ & $1.007024$ \\
        &       &        & $-\operatorname{Im}\Omega$ & $0.179781919$ & $0.179782$ \\
$(2,2)$ & 0.005 & 0.0016 & $\operatorname{Re}\Omega$ & $0.967540262$ & $0.967540$ \\
        &       &        & $-\operatorname{Im}\Omega$ & $0.193431019$ & $0.193432$ \\
$(2,2)$ & 0.050 & 0.1600 & $\operatorname{Re}\Omega$ & $0.992653212$ & $0.992654$ \\
        &       &        & $-\operatorname{Im}\Omega$ & $0.184778333$ & $0.184778$ \\
$(2,2)$ & 0.125 & 1.0000 & $\operatorname{Re}\Omega$ & $1.129873824$ & $1.129874$ \\
        &       &        & $-\operatorname{Im}\Omega$ & $0.135250399$ & $0.135250$ \\
\hline
\end{tabular}
\end{table}

As a second independent test, we set $U=0$ and compare the resulting scalar Schwarzschild spectrum from Eq.~\eqref{eq:qnm_Cplus_es} with the numerical results reported by Mamani et al.~\cite{EPJC82:897:2022}. Their frequencies are quoted in units of $M\omega$ and have therefore been converted to $\Omega=2M\omega$. Table~\ref{tab:qnm_schwarzschild_es} includes fundamental modes and overtones.

\begin{table}[h!]
\centering
\caption{Massless-scalar Schwarzschild QNM benchmark at $U=0$. Reference values from Mamani et al.~\cite{EPJC82:897:2022} are converted from $M\omega$ to $\Omega=2M\omega$.}
\label{tab:qnm_schwarzschild_es}
\begin{tabular}{ccc}
\hline
$(\ell,n)$ & $\Omega$ (this work) & $2M\omega$ \cite{EPJC82:897:2022} \\
\hline
$(0,0)$ & $0.220910-0.209791i$ & $0.220910-0.209792i$ \\
$(1,0)$ & $0.585872-0.195320i$ & $0.585872-0.195320i$ \\
$(1,1)$ & $0.528897-0.612515i$ & $0.528898-0.612514i$ \\
$(2,0)$ & $0.967288-0.193518i$ & $0.967288-0.193518i$ \\
$(2,1)$ & $0.927701-0.591208i$ & $0.927702-0.591208i$ \\
$(2,2)$ & $0.861088-1.017117i$ & $0.861088-1.017116i$ \\
\hline
\end{tabular}
\end{table}

Together, the two comparisons verify the radiative-sheet condition in complementary massive and massless Schwarzschild regimes, including both fundamental modes and overtones.

\subsection{Quasi-resonant QNM benchmark}
\label{subsec:quasiresonant_benchmark}

A more stringent test of the radiative-sheet condition is provided by massive scalar Schwarzschild QNMs in the weak-damping regime. Konoplya and Zhidenko computed the fundamental $\ell=0$ and $\ell=1$ trajectories using a Leaver continued fraction~\cite{PRSLA402:285:1985} with the Nollert improvement~\cite{PRD47:5253:1993,PLB609:377:2005}. Their Figs.~1 and 2 label the field masses along these trajectories but do not tabulate the corresponding complex frequencies. We therefore obtain the reference values directly from their published recurrence and solve Eq.~\eqref{eq:qnm_Cplus_es} at the same masses in the exact Schwarzschild limit.

Table~\ref{tab:quasiresonant_kz_es} displays representative points from the ten-point comparison. The last entries for each angular sector probe the regime in which the damping has become much smaller than in the massless mode.

\begin{table}[t]
\centering
\caption{Massive-scalar Schwarzschild QNM benchmark in the quasi-resonant regime. The frequencies are compared with an independent reconstruction of the Leaver--Nollert recurrence of Konoplya and Zhidenko~\cite{PLB609:377:2005}.}
\label{tab:quasiresonant_kz_es}
\small
\setlength{\tabcolsep}{2.2pt}
\begin{tabular}{ccccc}
\hline
$\ell$ & $M\mu$ & component & $C_+=0$ & Ref.~\cite{PLB609:377:2005} \\
\hline
0 & 0    & $\operatorname{Re}(M\omega)$ & 0.110454939080 & 0.110454939080 \\
  &      & $-\operatorname{Im}(M\omega)$ & 0.104895717087 & 0.104895717087 \\
0 & 0.30 & $\operatorname{Re}(M\omega)$ & 0.122513993012 & 0.122513993012 \\
  &      & $-\operatorname{Im}(M\omega)$ & 0.044224308210 & 0.044224308210 \\
0 & 0.40 & $\operatorname{Re}(M\omega)$ & 0.131245880734 & 0.131245880739 \\
  &      & $-\operatorname{Im}(M\omega)$ & 0.004053855953 & 0.004053855953 \\
1 & 0    & $\operatorname{Re}(M\omega)$ & 0.292936133267 & 0.292936133267 \\
  &      & $-\operatorname{Im}(M\omega)$ & 0.097659988914 & 0.097659988914 \\
1 & 0.50 & $\operatorname{Re}(M\omega)$ & 0.404542444396 & 0.404542444396 \\
  &      & $-\operatorname{Im}(M\omega)$ & 0.014468448007 & 0.014468448007 \\
1 & 0.53 & $\operatorname{Re}(M\omega)$ & 0.417176130592 & 0.417176130595 \\
  &      & $-\operatorname{Im}(M\omega)$ & 0.002175670347 & 0.002175670351 \\
\hline
\end{tabular}
\end{table}

Across the complete ten-point comparison, the largest complex difference is $5.77\times10^{-12}$. At the final displayed points, the damping magnitudes are smaller than their massless values by factors of approximately $25.9$ for $\ell=0$ and $44.9$ for $\ell=1$. The roots remain stable when the recurrence cutoff is increased in this weak-damping regime. Thus the same radiative-sheet condition in Eq.~\eqref{eq:qnm_Cplus_es} continues to reproduce the independent Schwarzschild spectrum as the modes approach the quasi-resonant regime.

\subsection{Schwarzschild QBS benchmark}
\label{subsec:schwarzschild_qbs_benchmark}

The bound-sheet condition in Eq.~\eqref{eq:qbs_Cplus_es} is tested independently in the exact Schwarzschild limit. Barranco et al.~\cite{PRD89:083006:2014} tabulate the first nine $\ell=1$ massive-scalar quasibound frequencies for $M\mu=0.20$ and $0.30$ in terms of Laplace frequencies $s_n$, for which $\operatorname{Re}s_n<0$ gives the decay rate and $\operatorname{Im}s_n>0$ the oscillation frequency. In the present $e^{-i\omega t}$ convention, their values are converted through $M\omega=\operatorname{Im}(Ms_n)+i\operatorname{Re}(Ms_n)$. Table~\ref{tab:qbs_massive_schwarzschild_es} compares the first three modes at each coupling with the roots of Eq.~\eqref{eq:qbs_Cplus_es}. The largest absolute difference over the six entries is $9.1\times10^{-8}$ in $M\omega$, consistent with the precision quoted in the published table.

\begin{table}[t]
\centering
\caption{Comparison of the $\ell=1$ quasibound-state frequencies with those reported in Table~1 of Barranco et al.~\cite{PRD89:083006:2014}. Their Laplace frequencies are converted through $M\omega=\operatorname{Im}(Ms_n)+i\operatorname{Re}(Ms_n)$. The radial index is written as $k=0,1,2$, corresponding to $n=1,2,3$ in Ref.~\cite{PRD89:083006:2014}.}
\label{tab:qbs_massive_schwarzschild_es}
\small
\setlength{\tabcolsep}{2.6pt}
\begin{tabular}{ccccc}
\hline
$M\mu$ & $k$ & component & this work & Ref.~\cite{PRD89:083006:2014} \\
\hline
$0.20$ & $0$ & $\operatorname{Re}(M\omega)$ & $0.1989526613$ & $0.1989527$ \\
       &     & $-\operatorname{Im}(M\omega)$ & $4.0604383\!\times\!10^{-8}$ & $4.060\!\times\!10^{-8}$ \\
$0.20$ & $1$ & $\operatorname{Re}(M\omega)$ & $0.1995374633$ & $0.19953747$ \\
       &     & $-\operatorname{Im}(M\omega)$ & $1.4735507\!\times\!10^{-8}$ & $1.473\!\times\!10^{-8}$ \\
$0.20$ & $2$ & $\operatorname{Re}(M\omega)$ & $0.1997415499$ & $0.19974155$ \\
       &     & $-\operatorname{Im}(M\omega)$ & $6.5827274\!\times\!10^{-9}$ & $6.582\!\times\!10^{-9}$ \\
$0.30$ & $0$ & $\operatorname{Re}(M\omega)$ & $0.2961923464$ & $0.2961924$ \\
       &     & $-\operatorname{Im}(M\omega)$ & $9.4556517\!\times\!10^{-6}$ & $9.4556\!\times\!10^{-6}$ \\
$0.30$ & $1$ & $\operatorname{Re}(M\omega)$ & $0.2983351096$ & $0.2983352$ \\
       &     & $-\operatorname{Im}(M\omega)$ & $3.6585517\!\times\!10^{-6}$ & $3.6585\!\times\!10^{-6}$ \\
$0.30$ & $2$ & $\operatorname{Re}(M\omega)$ & $0.2990799579$ & $0.29907996$ \\
       &     & $-\operatorname{Im}(M\omega)$ & $1.6491034\!\times\!10^{-6}$ & $1.6491\!\times\!10^{-6}$ \\
\hline
\end{tabular}
\end{table}

These benchmarks validate the global condition $C_+=0$ in the ordinary QNM, weak-damping, and quasibound regimes.

\section{Massive QNMs and quasi-resonances}
\label{sec:massive_qnm_quasiresonances}

The benchmark analysis establishes the radiative-sheet condition over the ordinary and weak-damping QNM regimes. The same condition, Eq.~\eqref{eq:qnm_Cplus_es}, can therefore be applied directly to the massive scalar spectrum of the Einstein--Skyrme geometry. To isolate the mode dependence at fixed background, we take $K=0.002$, $e=6$, and $M=1$.

\subsection{Massive QNM spectrum}
\label{subsec:massive_qnm_spectrum}

Table~\ref{tab:massive_qnm_Mmu03_es} gives a cross section of the spectrum at $M\mu=0.3$ for $\ell=0,1,2$, including the fundamental mode and the first two overtones, $n=0,1,2$. The roots are obtained from Eq.~\eqref{eq:qnm_Cplus_es} on the radiative sheet. The quoted digits are stable under an increase of the recurrence cutoff from $N=500$ to $N=800$; the largest change over the nine entries is $3.3\times10^{-9}$ in $M\omega$.

\begin{table}[ht]
\centering
\caption{Massive scalar QNMs of the Einstein--Skyrme black hole for $K=0.002$, $e=6$, and $M\mu=0.3$. The fundamental mode and the first two overtones are shown for $\ell=0,1,2$.}
\label{tab:massive_qnm_Mmu03_es}
\small
\setlength{\tabcolsep}{3.2pt}
\begin{tabular}{cccc}
\hline
$\ell$ & $n$ & $\operatorname{Re}(M\omega)$ & $-\operatorname{Im}(M\omega)$ \\
\hline
0 & 0 & $0.120221396$ & $0.037812830$ \\
0 & 1 & $0.078495083$ & $0.301924436$ \\
0 & 2 & $0.072469877$ & $0.537587102$ \\
1 & 0 & $0.326256724$ & $0.066111580$ \\
1 & 1 & $0.266727461$ & $0.249731615$ \\
1 & 2 & $0.227671894$ & $0.474318501$ \\
2 & 0 & $0.502223567$ & $0.079852973$ \\
2 & 1 & $0.473941278$ & $0.250534493$ \\
2 & 2 & $0.434107126$ & $0.444366748$ \\
\hline
\end{tabular}
\end{table}

The corresponding massless modes on the same Einstein--Skyrme background provide a direct reference for the effect of the scalar mass. The damping magnitude decreases in all nine families when the mass is raised from $M\mu=0$ to $M\mu=0.3$. For the fundamental modes, $-\operatorname{Im}(M\omega)$ changes from $0.0955185$ to $0.0378128$ for $\ell=0$, from $0.0893125$ to $0.0661116$ for $\ell=1$, and from $0.0885890$ to $0.0798530$ for $\ell=2$. The real part does not obey an analogous monotonic rule across all overtones. It increases for the three fundamental modes, whereas the overtone sectors show both increasing and decreasing shifts. At this fixed massive cross section, the reduction of the damping magnitude is common to all nine modes, whereas the shift of the oscillation frequency remains mode dependent. An independent massless-scalar calculation by Ahmed et al.~\cite{AhmedAlBadawiSakalli2026} provides a direct comparison at the same background point. For $\ell=2$, $n=0$, $K=0.002$, and $e=6$, their thirteenth-order WKB result, $M\omega=0.475424-0.088595i$, agrees with our value $M\omega=0.475425643-0.088588951i$ to within $6.3\times10^{-6}$ in absolute complex frequency.

A direct comparison can also be made with the first-order WKB results of Khasanov et al.~\cite{EPJC86:1080:2026} for the massless $\ell=2$, $n=0$ mode. Using $K\lambda=e^{-2}$ to express their parameter choices in our notation, for $(K,\lambda)=(0.015,0.1)$, $(0.015,0.3)$, and $(0.025,0.3)$ we obtain $M\omega=0.236040416-0.037504685i$, $0.236981391-0.037552257i$, and $0.108495965-0.013347071i$, respectively, compared with their WKB values $0.2431-0.0373i$, $0.2440-0.0374i$, and $0.1105-0.0133i$. The two calculations reproduce the same parameter dependence, with the residual numerical differences remaining at the percent level expected for the leading-order WKB approximation.

Beyond these massless comparisons, the massive Einstein--Skyrme frequencies in Table~\ref{tab:massive_qnm_Mmu03_es} were independently recomputed with the asymptotically improved continued fraction discussed in Sec.~\ref{subsec:minimal_solution_cf}. The largest absolute complex-frequency difference over the nine modes is $5.8\times10^{-10}$. The three fundamental modes were also verified by direct numerical integration of the original radial equation~\eqref{eq:radial_dimensional_es}, matching the ingoing and outgoing solutions along an anti-Stokes contour in the complex-$r$ plane; the continued-fraction and direct-integration frequencies agree to better than $4\times10^{-11}$.

\subsection{Quasi-resonant endpoints}
\label{subsec:quasiresonant_endpoints_es}

The weak-damping trend can be followed beyond the fixed-mass cross section by continuing each QNM branch toward the real axis. We parameterize the approach by $\gamma\equiv-\operatorname{Im}(M\omega)>0$ and follow each branch through six decreasing damping values, from $\gamma=10^{-4}$ down to $3\times10^{-7}$. At each fixed $\gamma$, Eq.~\eqref{eq:qnm_Cplus_es} is solved directly for $\operatorname{Re}(M\omega)$ and $M\mu$. The quasi-resonant endpoint corresponds to the limiting value $\gamma\to0$; the endpoint values at $\gamma=0$ are obtained from a quadratic extrapolation of the five smallest-$\gamma$ points. Repeating the extrapolation with a linear fit changes the endpoint variables by less than $10^{-9}$ for every branch. The recurrence-cutoff check between $N=1600$ and $N=2400$ is the limiting numerical test and remains below $5\times10^{-7}$ over the nine endpoints.

Table~\ref{tab:quasiresonant_endpoints_es} collects the resulting quasi-resonant critical masses and limiting real frequencies. At the smallest damping used in the continuation, all nine numerical branches lie within $10^{-6}$ in $M\mu$ of the extrapolated endpoint. The endpoint is therefore approached smoothly while the imaginary part tends to zero on the analytically continued QNM sheet.

\begin{table}[ht]
\centering
\caption{Quasi-resonant endpoints of the massive scalar QNM branches for $K=0.002$ and $e=6$. The table gives the critical field mass $M\mu_{\rm QR}$ and the limiting real frequency obtained as $-\operatorname{Im}(M\omega)\to0$.}
\label{tab:quasiresonant_endpoints_es}
\small
\setlength{\tabcolsep}{3.2pt}
\begin{tabular}{cccc}
\hline
$\ell$ & $n$ & $M\mu_{\rm QR}$ & $\operatorname{Re}(M\omega_{\rm QR})$ \\
\hline
0 & 0 & $0.399011$ & $0.130081$ \\
0 & 1 & $1.347370$ & $0.098587$ \\
0 & 2 & $2.297402$ & $0.096992$ \\
1 & 0 & $0.536775$ & $0.407890$ \\
1 & 1 & $1.121333$ & $0.287624$ \\
1 & 2 & $2.082829$ & $0.229100$ \\
2 & 0 & $0.822316$ & $0.688540$ \\
2 & 1 & $1.102508$ & $0.588698$ \\
2 & 2 & $1.854955$ & $0.463968$ \\
\hline
\end{tabular}
\end{table}

\begin{figure}[t]
\centering
\includegraphics[width=\columnwidth]{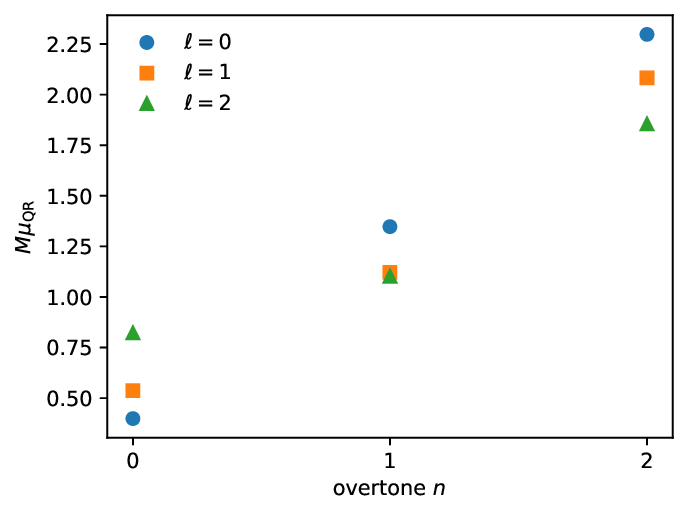}
\caption{Critical quasi-resonant mass $M\mu_{\rm QR}$ as a function of overtone number for $\ell=0,1,2$ at $K=0.002$ and $e=6$. The points are the endpoints listed in Table~\ref{tab:quasiresonant_endpoints_es}.}
\label{fig:quasiresonant_endpoints_es}
\end{figure}

For the fundamental branches, the critical mass increases with angular momentum, from $M\mu_{\rm QR}=0.399011$ at $\ell=0$ to $0.536775$ at $\ell=1$ and $0.822316$ at $\ell=2$. The ordering changes in the overtone sectors. For $n=1$, the endpoints satisfy $M\mu_{\rm QR}(\ell=2)<M\mu_{\rm QR}(\ell=1)<M\mu_{\rm QR}(\ell=0)$, and the same ordering persists for $n=2$. Figure~\ref{fig:quasiresonant_endpoints_es} displays this crossover and also shows the strong increase of the critical mass with overtone number within each angular sector.

The endpoint structure is thus not captured by a single monotonic ordering in $\ell$. Even at fixed background parameters, the critical mass depends strongly on both angular momentum and overtone number, and the overtone dependence can reverse the ordering found for the fundamental branches.

The weak-damping continuation was further checked at the smallest damping used, $\gamma=3\times10^{-7}$, by recomputing the $n=0$, $\ell=0,1,2$ branches with the asymptotically improved continued fraction. The resulting values of both $\operatorname{Re}(M\omega)$ and $M\mu$ reproduce those obtained from the direct $C_+$ projection within the numerical accuracy quoted for the continuation.

\section{Global quasibound-state spectrum}
\label{sec:global_qbs_spectrum}

The bound-sheet condition in Eq.~\eqref{eq:qbs_Cplus_es} can be applied directly to the massive scalar quasibound spectrum of the Einstein--Skyrme geometry. To isolate the bound-state structure at fixed background, we take $K=0.002$, $e=6$, $M=1$, and $M\mu=0.3$. Within each angular sector we label the radial sequence by $k=0,1,2$, with $k=0$ denoting the least-excited quasibound state.

\subsection{Global QBS tower}
\label{subsec:global_qbs_tower}

Table~\ref{tab:qbs_tower_Mmu03_es} lists the first three bound-sheet roots for $\ell=0,1,2$. All nine modes lie in the lower half of the complex-frequency plane and satisfy the positive-frequency bound-state inequality $\operatorname{Re}(M\omega)<M\mu\sqrt{A}$. For the present background, $A=1-8\pi K$ gives the asymptotic threshold $M\mu\sqrt{A}=0.292362971$. The roots are stable when the recurrence cutoff is increased from $N=500$ to $N=900$; the largest complex-frequency change over the nine states is $7.3\times10^{-21}$.

\begin{table}[ht]
\centering
\caption{Massive scalar quasibound states of the Einstein--Skyrme black hole for $K=0.002$, $e=6$, and $M\mu=0.3$. The first three radial states are shown for $\ell=0,1,2$.}
\label{tab:qbs_tower_Mmu03_es}
\small
\setlength{\tabcolsep}{3.0pt}
\begin{tabular}{cccc}
\hline
$\ell$ & $k$ & $\operatorname{Re}(M\omega)$ & $-\operatorname{Im}(M\omega)$ \\
\hline
0 & 0 & $0.278075182$ & $1.130757209\!\times\!10^{-2}$ \\
0 & 1 & $0.288165319$ & $1.850050674\!\times\!10^{-3}$ \\
0 & 2 & $0.290463524$ & $5.561510117\!\times\!10^{-4}$ \\
1 & 0 & $0.288177783$ & $9.472517124\!\times\!10^{-6}$ \\
1 & 1 & $0.290505423$ & $3.856995046\!\times\!10^{-6}$ \\
1 & 2 & $0.291329970$ & $1.774407893\!\times\!10^{-6}$ \\
2 & 0 & $0.290665783$ & $2.937356350\!\times\!10^{-11}$ \\
2 & 1 & $0.291398908$ & $1.914778328\!\times\!10^{-11}$ \\
2 & 2 & $0.291743991$ & $1.165268899\!\times\!10^{-11}$ \\
\hline
\end{tabular}
\end{table}

For each angular sector, increasing $k$ moves the real part toward the asymptotic threshold while reducing the damping magnitude. For $\ell=0$, the separation from the threshold decreases from $0.0142878$ at $k=0$ to $0.00189945$ at $k=2$; for $\ell=2$, it decreases from $0.00169719$ to $0.000618979$ over the same radial sequence. The bound states therefore form angular-momentum-dependent towers that accumulate toward the threshold from below.

The same bound-sheet spectrum was also recomputed with the asymptotically improved continued fraction discussed in Sec.~\ref{subsec:minimal_solution_cf}. The largest absolute complex-frequency difference over the nine states in Table~\ref{tab:qbs_tower_Mmu03_es} is $4.95\times10^{-10}$. The $k=0$ states with $\ell=0,1,2$ were additionally verified by direct numerical integration of the original radial equation~\eqref{eq:radial_dimensional_es}, matching the ingoing horizon solution to the exponentially decaying solution at infinity; the continued-fraction and direct-integration frequencies agree to better than $10^{-12}$.

\subsection{Binding and damping hierarchy}
\label{subsec:qbs_binding_damping_hierarchy}

The damping scales are much more strongly separated across the angular sectors than along a single radial tower. For the fundamental states $k=0$, the damping decreases from $1.13\times10^{-2}$ at $\ell=0$ to $9.47\times10^{-6}$ at $\ell=1$ and $2.94\times10^{-11}$ at $\ell=2$. The $\ell=2$ fundamental is therefore damped by a factor of about $3.8\times10^{8}$ less than the corresponding $\ell=0$ state. The same hierarchy persists for $k=1$ and $k=2$, with all three $\ell=2$ states remaining at the $10^{-11}$ damping scale.

\begin{figure}[t]
\centering
\includegraphics[width=\columnwidth]{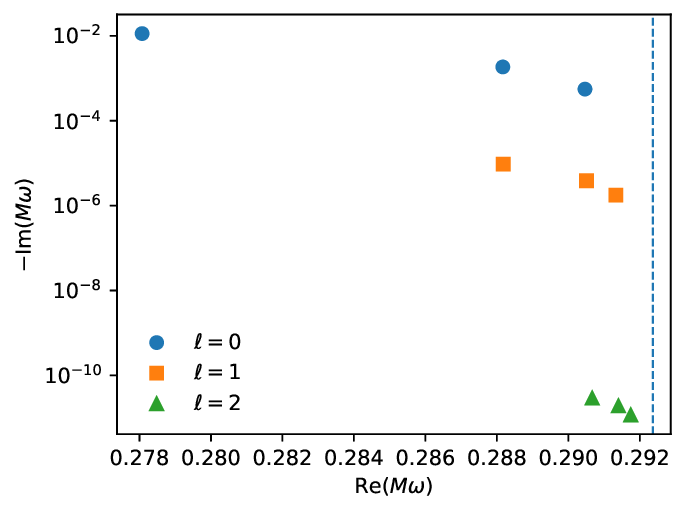}
\caption{Quasibound-state damping hierarchy for $K=0.002$, $e=6$, and $M\mu=0.3$. The nine points are the states listed in Table~\ref{tab:qbs_tower_Mmu03_es}; the vertical dashed line marks the asymptotic threshold $M\mu\sqrt{A}=0.292362971$. For each fixed $\ell$, the points are ordered from left to right with increasing radial overtone number, $k=0,1,2$.}
\label{fig:qbs_tower_Mmu03_es}
\end{figure}

Figure~\ref{fig:qbs_tower_Mmu03_es} displays the nine roots on a logarithmic damping scale. Within each $\ell$ sector, increasing $k$ shifts the state toward the threshold and lowers $-\operatorname{Im}(M\omega)$, whereas increasing $\ell$ at fixed radial level produces a much stronger suppression of the decay rate. Since the characteristic decay time is inversely proportional to $-\operatorname{Im}\omega$, the higher-angular-momentum sectors contain extremely long-lived quasibound states even at the same fixed field mass and background parameters.

The fixed-background spectrum thus combines two distinct structures: radial accumulation toward the bound-state threshold and a pronounced angular-momentum hierarchy in the damping rates.

\section{Global spectrum versus Heun polynomiality}
\label{sec:global_vs_polynomiality}

The quasibound spectrum in Sec.~\ref{sec:global_qbs_spectrum} is selected by the global bound-sheet condition in Eq.~\eqref{eq:qbs_Cplus_es}. The confluent-Heun equation also admits polynomial special solutions, but polynomial termination imposes algebraic conditions on the local horizon series that are not identical to the horizon-to-infinity connection condition. The distinction can be tested directly at fixed $K=0.002$, $e=6$, $M=1$, $M\mu=0.4$, and $\ell=1$.

\subsection{Complete polynomiality criterion}
\label{subsec:complete_polynomiality_criterion}

For the horizon-regular solution of Eq.~\eqref{eq:che_es}, write the local series about $\xi=1$ as
\begin{equation}
 y_{\rm H}(\xi)=\sum_{j=0}^{\infty}a_j(\xi-1)^j.
 \label{eq:horizon_local_series_poly_es}
\end{equation}
The recurrence is initialized by $a_{-1}=0$ and the horizon normalization $a_0=1$. Substitution into the CHE gives
\begin{align}
 &(j+1)(j+1-\mu_1)a_{j+1}
 \nonumber\\
 &\quad+\Big[j(j-1)+(\alpha+2-\mu_0-\mu_1)j
       +\beta_0+\beta_1\Big]a_j
 \nonumber\\
 &\quad+\Big[\alpha(j-1)+\beta_1\Big]a_{j-1}=0.
 \label{eq:local_heun_recurrence_poly_es}
\end{align}
With $\sigma_1=-\beta_1/\alpha$ as defined in Eq.~\eqref{eq:sigma12_es}, and with $N\in\mathbb{N}_0$ denoting the candidate polynomial degree, a polynomial solution requires both
\begin{equation}
 \sigma_1=N,
 \qquad
 a_{N+1}=0.
 \label{eq:complete_polynomiality_es}
\end{equation}
The first relation makes the coefficient multiplying $a_N$ vanish at the next recurrence step, while the second terminates the series at degree $N$; together they force all subsequent coefficients to vanish \cite{JPA43:035203:2010,FRANK2010}. The case $N=0$ is admissible and corresponds to a constant Heun polynomial. In the shifted notation used in Ref.~\cite{EPJC86:343:2026}, this is the level $n=N+1=1$.

For the bound-state branch in Eq.~\eqref{eq:qbs_Cplus_es}, $h=-\kappa$. Since $H=dh$ by Eq.~\eqref{eq:h_H_conditions}, this gives $H=-d\kappa$, so the prefactor $e^{H\xi}$ in the radial factorization~\eqref{eq:radial_factorization_es} is exponentially decaying at infinity. If the horizon-regular solution terminates at degree $N$, $y_{\rm H}$ contributes only algebraic powers of $\xi$ and therefore cannot generate the opposite exponential behavior $e^{-H\xi}$ associated with $R_\infty^{(-)}$ in Eq.~\eqref{eq:asymptotic_minus_es}. Its coefficient $\mathcal B$ in the connection formula~\eqref{eq:radial_connection_decomposition_es} consequently vanishes. Using Eq.~\eqref{eq:Cplus_B_es}, this implies $C_+=0$, which is precisely the QBS condition~\eqref{eq:qbs_Cplus_es}. Denoting the complete polynomial subclass by $\mathcal P$ and the global QBS spectrum by $\mathcal G_{\rm QBS}$, complete Heun polynomiality is therefore sufficient for a quasibound state, so that $\mathcal P\subseteq\mathcal G_{\rm QBS}$.

This inclusion refers to the complete two-condition criterion in Eq.~\eqref{eq:complete_polynomiality_es}. By contrast, the truncation prescription used to construct the quasibound spectrum in Ref.~\cite{EPJC86:343:2026}, with the Einstein--Skyrme radial parameters corrected in Ref.~\cite{EPJC86:701:2026}, imposes only its first condition. It is therefore necessary for polynomiality but does not by itself impose the termination condition $a_{N+1}=0$. Independently, a physical QBS must satisfy the global connection condition in Eq.~\eqref{eq:qbs_Cplus_es}.

\subsection{Global QBS roots and polynomiality}
\label{subsec:global_qbs_polynomiality_test}

For $K=0.002$, $e=6$, $M\mu=0.4$, and $\ell=1$, the first three global QBS roots are listed in Table~\ref{tab:global_qbs_polynomiality_es}. The corresponding values of $\sigma_1$ are listed directly in the fourth column. The same frequencies are evaluated with the finite-order global projection $C_+^{(120)}$ defined by Eq.~\eqref{eq:CplusN_es}.

\begin{table}[ht]
\centering
\caption{Global QBS roots for $K=0.002$, $e=6$, $M\mu=0.4$, and $\ell=1$. The fourth column gives $\sigma_1=-\beta_1/\alpha$, while the last column gives the finite-order global projection.}
\label{tab:global_qbs_polynomiality_es}
\scriptsize
\setlength{\tabcolsep}{1.2pt}
\begin{tabular}{ccccc}
\hline
$k$ & $\operatorname{Re}(M\omega)$ & $-\operatorname{Im}(M\omega)$ & $\sigma_1$ & $|C_+^{(120)}|$ \\
\hline
0 & $0.378313343$ & $6.35957306\!\times\!10^{-4}$ & $\begin{array}{c}0.583054\\+0.801528i\end{array}$ & $1.54\!\times\!10^{-15}$ \\
1 & $0.384795543$ & $2.74028117\!\times\!10^{-4}$ & $\begin{array}{c}1.560424\\+0.793736i\end{array}$ & $1.20\!\times\!10^{-12}$ \\
2 & $0.387086757$ & $1.24178741\!\times\!10^{-4}$ & $\begin{array}{c}2.553019\\+0.790665i\end{array}$ & $1.79\!\times\!10^{-10}$ \\
\hline
\end{tabular}
\end{table}

The global projection is already close to zero at $N=120$, whereas all three values of $\sigma_1$ have nonzero imaginary parts and therefore cannot belong to $\mathbb{N}_0$. These physical QBSs fail even the first polynomiality condition and hence cannot belong to the Heun-polynomial subclass. The global condition therefore identifies physical quasibound states that are not captured by the complete polynomial criterion.

\subsection{Local truncation candidates}
\label{subsec:local_truncation_candidates_es}

The converse test reproduces the single-condition prescription employed in Refs.~\cite{EPJC86:343:2026,EPJC86:701:2026}: the first condition in Eq.~\eqref{eq:complete_polynomiality_es} is imposed by solving $\sigma_1=N$ for $N=0,1,2,3$. This gives the four frequencies in Table~\ref{tab:local_truncation_candidates_es}. The first condition is satisfied to better than $2.5\times10^{-89}$ in $|\sigma_1-N|$ for all four candidates. The remaining two columns test the second polynomial condition and the global QBS condition independently.

\begin{table}[ht]
\centering
\caption{Candidates obtained from the first Heun truncation condition at $K=0.002$, $e=6$, $M\mu=0.4$, and $\ell=1$. The quantities $|a_{N+1}|$ and $|C_+^{(120)}|$ test complete polynomial termination and the global QBS condition, respectively.}
\label{tab:local_truncation_candidates_es}
\small
\setlength{\tabcolsep}{2.5pt}
\begin{tabular}{ccccc}
\hline
$N$ & $\operatorname{Re}(M\omega)$ & $-\operatorname{Im}(M\omega)$ & $|a_{N+1}|$ & $|C_+^{(120)}|$ \\
\hline
0 & $0.381467120$ & $1.70108882\!\times\!10^{-2}$ & $1.089575$ & $1.88056$ \\
1 & $0.384618126$ & $4.66237205\!\times\!10^{-3}$ & $0.516385$ & $3.41917$ \\
2 & $0.386782708$ & $1.79041903\!\times\!10^{-3}$ & $0.296308$ & $8.70911$ \\
3 & $0.387901922$ & $8.45338842\!\times\!10^{-4}$ & $0.201147$ & $31.0658$ \\
\hline
\end{tabular}
\end{table}

None of the four candidates satisfies $a_{N+1}=0$, so the first truncation relation does not produce a Heun polynomial at these frequencies. Their global projections are also of order unity or larger rather than zero. Thus the single local truncation condition selects neither complete polynomial solutions nor the global QBS roots at this parameter point.

\subsection{Geometric comparison in the complex-frequency plane}
\label{subsec:geometric_global_poly_es}

\begin{figure}[b]
\centering
\includegraphics[width=\columnwidth]{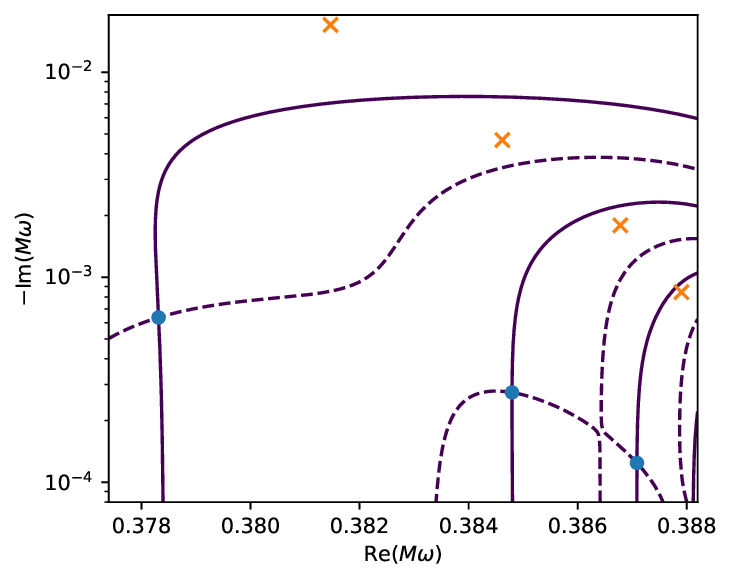}
\caption{Global and local spectral conditions in the complex-frequency plane for $K=0.002$, $e=6$, $M\mu=0.4$, and $\ell=1$. Solid and dashed curves denote $\operatorname{Re}C_+^{(120)}=0$ and $\operatorname{Im}C_+^{(120)}=0$, respectively. Filled circles are the global QBS roots from Table~\ref{tab:global_qbs_polynomiality_es}; crosses are the candidates obtained from $\sigma_1=N$, $N=0,1,2,3$, listed in Table~\ref{tab:local_truncation_candidates_es}.}
\label{fig:global_vs_polynomiality_es}
\end{figure}

Figure~\ref{fig:global_vs_polynomiality_es} gives a geometric view of the same distinction. The solid and dashed curves are the zero contours of the real and imaginary parts of the finite-order projection $C_+^{(120)}$ on the bound sheet. The global QBS frequencies lie at their intersections, while the frequencies selected by the first local truncation condition do not. None of the crossed candidates satisfies the second condition $a_{N+1}=0$. Accordingly, no complete Heun-polynomial solution occurs among the $N=0,1,2,3$ candidates displayed in this frequency window, and therefore no separate polynomial point appears in Fig.~\ref{fig:global_vs_polynomiality_es}.

Taken together, the algebraic tests in Tables~\ref{tab:global_qbs_polynomiality_es} and \ref{tab:local_truncation_candidates_es} and their geometric representation in Fig.~\ref{fig:global_vs_polynomiality_es} establish that the converse implication does not hold: physical quasibound states exist outside the Heun-polynomial subclass. Combined with the implication established in Sec.~\ref{subsec:complete_polynomiality_criterion}, this gives $\mathcal P\subsetneq\mathcal G_{\rm QBS}$: complete Heun polynomiality is sufficient but not necessary for the global quasibound spectrum. Moreover, the single truncation relation employed in Refs.~\cite{EPJC86:343:2026,EPJC86:701:2026} does not by itself define even this polynomial subset, since the independent termination condition $a_{N+1}=0$ in Eq.~\eqref{eq:complete_polynomiality_es} must also be satisfied.

\section{Skyrme-parameter atlas}
\label{sec:skyrme_parameter_atlas}

Sections~\ref{sec:massive_qnm_quasiresonances} and \ref{sec:global_qbs_spectrum} characterized the radiative and bound spectra at the fixed background $K=0.002$, $e=6$. We now resolve the dependence on the two Skyrme parameters by sampling the $5\times5$ grid $K=0.001,0.002,\ldots,0.005$ and $e=4,5,\ldots,8$, with $M=1$. Every grid point remains in the nonextremal sector defined by Eq.~\eqref{eq:nonextremal_condition}. To compare representative long-lived structures without changing mode labels across the scan, we track the fundamental $\ell=2$ QNM endpoint, $(\ell,n)=(2,0)$, and the least-excited $\ell=2$ quasibound state, $(\ell,k)=(2,0)$, at $M\mu=0.3$. The resulting maps probe two different manifestations of the global condition in Eq.~\eqref{eq:global_spectral_condition_es}: the quasi-resonant endpoint selected by the radiative-sheet condition~\eqref{eq:qnm_Cplus_es} and the QBS damping rate selected by the bound-sheet condition~\eqref{eq:qbs_Cplus_es}.

\subsection{Quasi-resonant endpoint atlas}
\label{subsec:qr_endpoint_atlas_es}

\begin{figure}[t]
\centering
\includegraphics[width=\columnwidth]{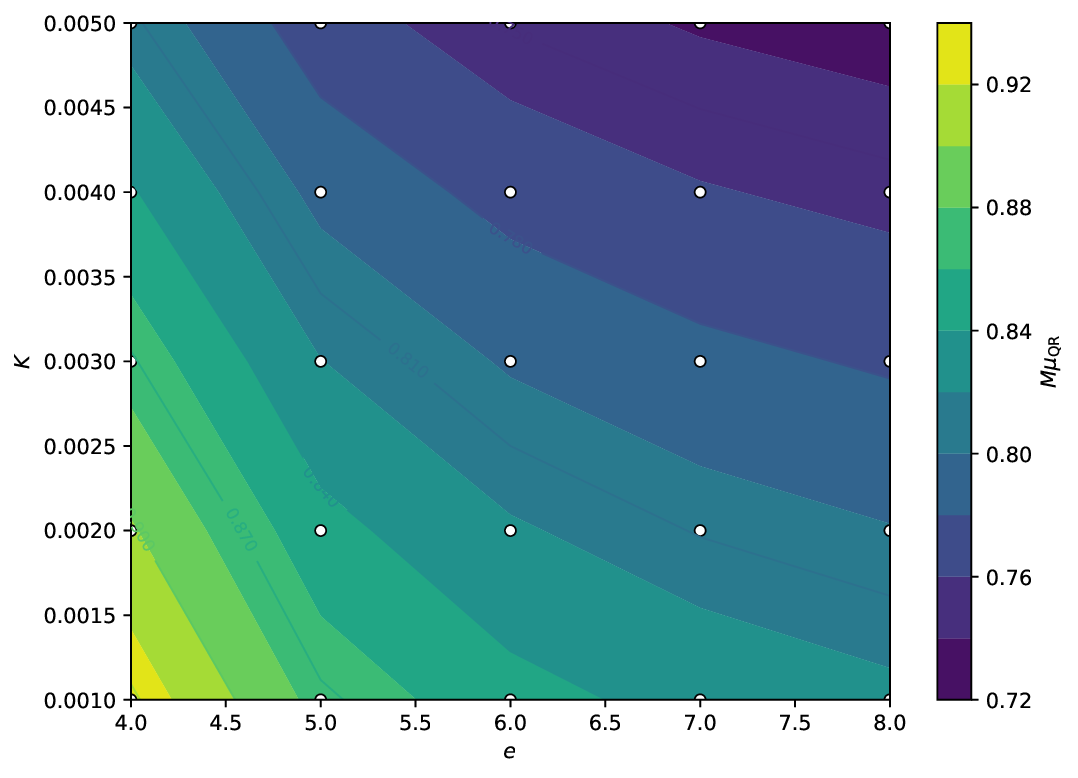}
\caption{Quasi-resonant endpoint atlas in the $(K,e)$ plane for the fundamental $\ell=2$ QNM branch, $(\ell,n)=(2,0)$. The color scale gives the critical scalar mass $M\mu_{\rm QR}$ at which the radiative-sheet branch reaches $-\operatorname{Im}(M\omega)\to0$. The markers denote the 25 computed grid points; the filled contours are interpolated between these points only to display the two-parameter trend.}
\label{fig:muQR_atlas_es}
\end{figure}

Section~\ref{subsec:quasiresonant_endpoints_es} determined the quasi-resonant endpoints at the fixed background $K=0.002$, $e=6$ by continuing each radiative-sheet QNM branch toward $-\operatorname{Im}(M\omega)\to0$. We apply the same construction, enforcing Eq.~\eqref{eq:qnm_Cplus_es}, to the $(\ell,n)=(2,0)$ branch at every point of the $(K,e)$ grid. Figure~\ref{fig:muQR_atlas_es} shows the resulting critical mass $M\mu_{\rm QR}(K,e)$.

As shown in Fig.~\ref{fig:muQR_atlas_es}, across the sampled domain, $M\mu_{\rm QR}$ decreases monotonically along every fixed-$e$ column as $K$ increases and along every fixed-$K$ row as $e$ increases. The largest value, $M\mu_{\rm QR}=0.932865$, occurs at $(K,e)=(0.001,4)$, whereas the smallest, $M\mu_{\rm QR}=0.731318$, occurs at $(0.005,8)$. The change between these extrema is about $21.6\%$. Thus both parameter variations shift the quasi-resonant endpoint of this branch toward smaller scalar masses over the grid studied.

The two trends should not be conflated with a single effective Skyrme-strength parameter. Equations~\eqref{eq:A_def} and \eqref{eq:es_metric_function} show that $K$ changes the asymptotic constant $A=1-8\pi K$, whereas $e$ controls the coefficient $4\pi/e^2$ of the $r^{-2}$ term. The atlas therefore records the common spectral direction produced by two geometrically distinct deformations. All 25 endpoints pass the endpoint-extrapolation and recurrence-cutoff stability checks, with the radiative-sheet sign choice verified independently; the largest internal endpoint uncertainty estimate in $M\mu_{\rm QR}$ is $6.3\times10^{-7}$, well below the variation across neighboring grid points.

\subsection{Quasibound-state damping atlas}
\label{subsec:qbs_damping_atlas_es}

\begin{figure}[t]
\centering
\includegraphics[width=\columnwidth]{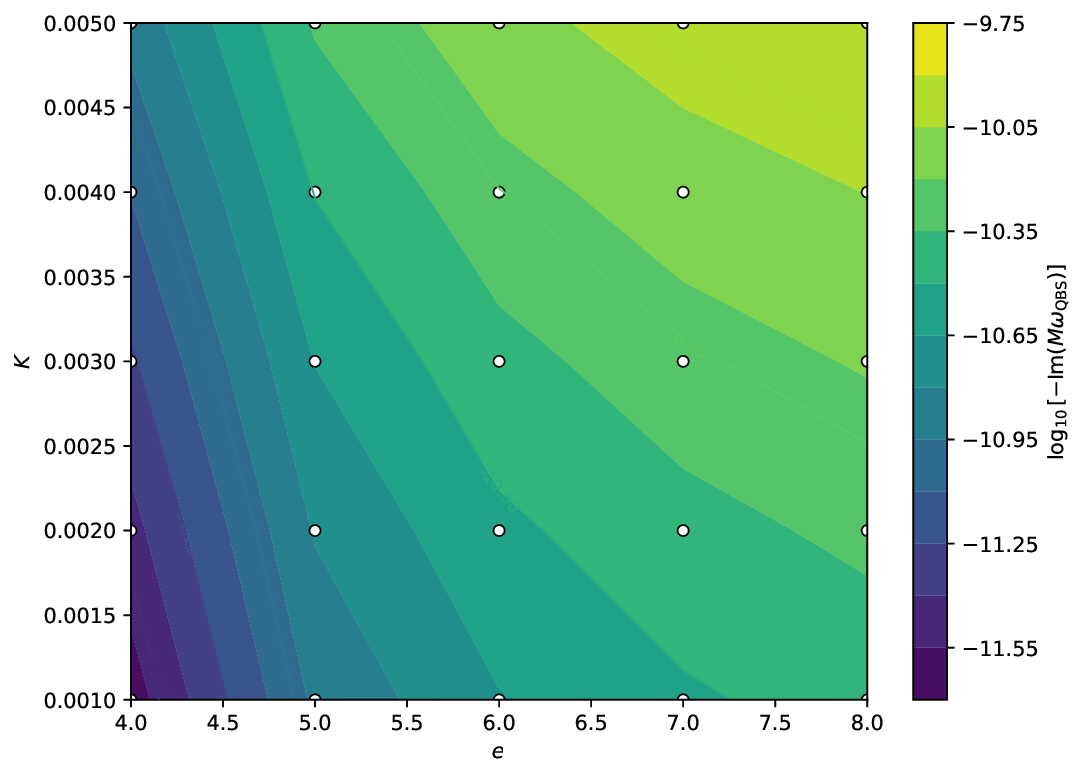}
\caption{Quasibound-state damping atlas in the $(K,e)$ plane for $(\ell,k)=(2,0)$ at $M\mu=0.3$. The color scale gives $\log_{10}[-\operatorname{Im}(M\omega_{\rm QBS})]$, so less negative values correspond to stronger damping. The markers denote the 25 computed grid points; the filled contours are interpolated between these points only to display the two-parameter trend.}
\label{fig:qbs_damping_atlas_es}
\end{figure}

The fixed-background spectrum in Sec.~\ref{subsec:qbs_binding_damping_hierarchy} shows that the $(\ell,k)=(2,0)$ state at $M\mu=0.3$ is extremely long-lived. We now keep this field mass and mode label fixed while solving the bound-sheet condition~\eqref{eq:qbs_Cplus_es} over the same grid. Figure~\ref{fig:qbs_damping_atlas_es} displays $\log_{10}[-\operatorname{Im}(M\omega_{\rm QBS})]$, so that the large dynamical range of the decay rate remains visible across the full parameter domain.

As shown in Fig.~\ref{fig:qbs_damping_atlas_es}, the damping magnitude increases monotonically with both $K$ and $e$ on the sampled grid. It rises from $-\operatorname{Im}(M\omega)=2.39\times10^{-12}$ at $(K,e)=(0.001,4)$ to $1.27\times10^{-10}$ at $(0.005,8)$, giving a dynamic range of approximately $53$. Since the amplitude e-folding time satisfies $\tau/M=1/[-\operatorname{Im}(M\omega)]$, the same scan changes the QBS lifetime by the inverse factor: the state at the high-$K$, high-$e$ corner is about 53 times shorter-lived than at the low-$K$, low-$e$ corner. All 25 QBS roots pass the recurrence-cutoff stability check, and the bound-sheet sign choice is verified independently. The maximum conservative complex-frequency uncertainty is $3.0\times10^{-24}$.

The two maps therefore expose complementary parameter dependence within the same global spectral construction. Increasing either $K$ or $e$ over the domain studied lowers the critical mass at which the $(\ell,n)=(2,0)$ radiative branch becomes quasi-resonant, while at fixed $M\mu=0.3$ it increases the damping of the $(\ell,k)=(2,0)$ bound state and shortens its lifetime. The background parameters thus tune distinct long-lived observables in the radiative and bound sectors rather than producing a universal shift of all spectral scales in the same direction.

\section{Discussion}
\label{sec:discussion}

The combined spectral picture is most informative when read through the relations among the spectral sectors rather than as separate inventories of modes. Three distinctions organize that interpretation: long-lived radiative and bound states arise on different analytic sheets even when their frequencies lie close to the real axis; the Einstein--Skyrme parameters need not affect those sectors in the same way; and exact Heun termination represents a stronger algebraic requirement than the global boundary condition that defines the physical spectrum. These points also clarify what the single connection formulation established here does, and does not, imply.

\subsection{One global condition across two spectral sheets}
\label{subsec:discussion_global_sheets}

The common equation $C_+(\Omega,h)=0$ does not erase the physical distinction between QNMs and QBSs; it makes that distinction precise. A quasi-resonant QNM remains the endpoint of a branch selected on the radiative sheet, with the unwanted incoming channel removed as $-\operatorname{Im}\omega\to0^+$. A QBS is instead selected on the bound sheet by eliminating the exponentially growing asymptotic channel. Consequently, proximity to the real-frequency axis is not by itself a criterion for identifying the two kinds of state: the QNM branch remains tied to the analytically continued outgoing/radiative selection, whereas the QBS branch is selected by exponential decay at infinity. The two long-lived limits are therefore connected analytically through the same horizon-to-infinity coefficient, but they represent different spectral sectors.

The independent benchmarks sharpen this interpretation. The agreement with the Leaver--Nollert reconstruction in the quasi-resonant Schwarzschild regime \cite{PLB609:377:2005} and with the Schwarzschild QBS data of Barranco et al.~\cite{PRD89:083006:2014} is significant because those spectra are obtained with boundary conditions implemented through numerical constructions different from the present CHE/Jaff\'e projection. Their agreement on the two sides of the sheet structure supports the identification of the continued roots as physical QNM and QBS branches rather than artifacts of a particular recurrence representation. WKB, time-domain, and continued-fraction methods remain complementary tools with different practical strengths \cite{CQG26:163001:2009,RMP83:793:2011}. Standard WKB treatments can become inaccurate in the massive quasi-resonant regime \cite{EPJC85:924:2025}, while straightforward continued-fraction truncations become increasingly sensitive to the large-order remainder as the dominant and minimal recurrence branches lose separation. Asymptotic remainder acceleration, such as the Nollert improvement~\cite{PRD47:5253:1993}, addresses precisely this difficulty. In the present formulation, the corresponding large-order information is incorporated explicitly through the branches $F_k^{(\pm)}$, allowing the unwanted connection amplitude $C_+$ to be extracted directly. The distinction is therefore one of formulation and numerical implementation, rather than an intrinsically different or better-conditioned spectral condition than an asymptotically improved continued fraction.

\subsection{Long-lived massive spectrum and Skyrme-parameter control}
\label{subsec:discussion_long_lived}

Once the two sheets are kept distinct, the results reveal two different routes to long-lived massive behavior. On the radiative sheet, longevity is produced as a QNM branch approaches its quasi-resonant endpoint. The nontrivial ordering of those endpoints across angular and overtone families shows that this limit cannot be reduced to a single monotonic rule in $\ell$ or $n$: it is a property of the full spectral branch. On the bound sheet, by contrast, longevity is tied to confinement below the asymptotic mass threshold and to weak leakage into the horizon. The strong angular hierarchy of the QBS damping is then naturally consistent with an increasing centrifugal barrier suppressing that leakage. Thus similar small values of $-\operatorname{Im}\omega$ can arise from physically different spectral mechanisms.

The parameter atlas reinforces that distinction rather than collapsing it into a single notion of a ``stronger'' or ``weaker'' Skyrme effect. Increasing either $K$ or $e$ over the sampled domain moves the tracked quasi-resonant endpoint toward smaller scalar mass, while the same parameter changes increase the damping of the representative QBS at fixed $M\mu$. These responses need not coincide because the two parameters also enter the geometry differently: $K$ changes the asymptotic constant $A=1-8\pi K$ and hence the bound-state threshold $\mu\sqrt{A}$, whereas $e$ controls the $r^{-2}$ term in Eq.~\eqref{eq:es_metric_function}. The atlas therefore indicates at least two distinct channels of spectral response to the background: displacement of the radiative endpoint and modification of the bound-state lifetime. A single scalar measure of ``Skyrme strength'' would obscure that structure.

\subsection{Global boundary conditions versus Heun polynomiality}
\label{subsec:discussion_polynomiality}

The strict inclusion established in Sec.~\ref{sec:global_vs_polynomiality}, $\mathcal P\subsetneq\mathcal G_{\rm QBS}$, changes the role that Heun polynomial solutions should be assigned in the spectral problem. Complete Heun-polynomial solutions, when they occur, belong to a restricted algebraically terminating subclass of the globally quantized spectrum; polynomiality itself is not the mechanism that quantizes that spectrum. The physical eigenvalue condition is imposed by the connection coefficient between the horizon-selected solution and the admissible asymptotic channel; polynomiality adds further local algebraic constraints on that same solution. Exact solvability and spectral admissibility can therefore overlap without being equivalent.

This distinction is important whenever a local Heun truncation is used as a spectral prescription. Unless an equivalence with the endpoint boundary condition is independently established, termination of the local series cannot substitute for the global connection test. In the present problem, complete termination requires both conditions in Eq.~\eqref{eq:complete_polynomiality_es}, whereas the QBS spectrum is fixed by Eq.~\eqref{eq:qbs_Cplus_es}. The single relation $\sigma_1=N$ used in Refs.~\cite{EPJC86:343:2026,EPJC86:701:2026} provides a concrete example: by itself it enforces neither the second termination condition nor the vanishing of the forbidden asymptotic amplitude. The broader conclusion is thus methodological rather than model-specific: local algebraic simplification must be distinguished from global spectral quantization.

\subsection{Scope and limitations}
\label{subsec:discussion_scope}

The present analysis is restricted to a test massive scalar field on the exact static Einstein--Skyrme background. It does not constitute a complete perturbative stability analysis of the coupled Einstein--Skyrme system, for which gravitational and Skyrme-field perturbations would have to be included. Stable branches are known for other Einstein--Skyrme black-hole configurations under symmetry-restricted perturbations \cite{PLB285:21:1992,PRD64:084019:2001}, but a corresponding coupled stability analysis of the exact Canfora--Maeda background remains a separate problem.

The spectral construction also assumes the nonextremal geometry of Eq.~\eqref{eq:nonextremal_condition}. As $r_+\to r_-$, the two horizon singularities coalesce and the nonextremal confluent-Heun/Jaff\'e construction used here becomes degenerate. Consequently, the QBS towers obtained in the present analysis cannot be extrapolated naively to extremality. Near-extremal charged black-hole systems are known to exhibit qualitatively modified quasibound spectra \cite{EPJC77:351:2017}, which makes the corresponding Einstein--Skyrme limit an interesting problem for future study. The generic large-order formulation employed here is likewise derived for $h\neq0$; the degenerate threshold $h=0$ is approached by continuation, as in the quasi-resonant analysis, rather than evaluated directly with that expansion.

The numerical survey is likewise representative rather than exhaustive. The detailed fixed-background spectra cover $\ell,n,k\leq2$, and the two-dimensional atlas follows the $(2,0)$ QNM endpoint and the $(2,0)$ QBS over a finite nonextremal $(K,e)$ grid. The monotonic parameter trends established in Sec.~\ref{sec:skyrme_parameter_atlas} are therefore statements about that sampled domain and those tracked branches, not global theorems for every mode or every admissible Einstein--Skyrme black hole.

Finally, the metric itself belongs to a broader asymptotically locally flat geometric setting. The spherical Einstein--Skyrme solution has been interpreted as a Barriola--Vilenkin-type black hole with a Skyrme-induced $r^{-2}$ contribution \cite{PRD87:084049:2013,EPJC78:659:2018}. Consequently, qualitative features such as long-lived massive modes or parameter-dependent barrier effects should not be assumed to be unique to the Skyrme model solely from the form of the metric. The specific content established here is narrower: a single global CHE connection condition organizes the radiative and bound spectra of this Einstein--Skyrme geometry, reproduces independent limiting benchmarks, resolves quasi-resonant and QBS long-lived structures, quantifies their dependence on the physical Skyrme parameters, and separates those global spectra from the local Heun-polynomial subclass.

Taken as a whole, these results separate three levels that are easily conflated in massive black-hole spectroscopy: the analytic structure that unifies the spectral sheets, the physical mechanisms that generate long-lived radiative and bound modes, and the additional algebraic restrictions associated with exact polynomial solutions. Keeping these levels distinct is what allows the QNM, quasi-resonant, QBS, and polynomial sectors to be compared within one consistent global framework.

\section{Conclusions}
\label{sec:conclusions}

We developed a unified global framework for the massive-scalar quasinormal-mode and quasibound-state spectra of the static Einstein--Skyrme black hole. Rather than treating the two sectors through separate quantization prescriptions, both are obtained from the same horizon-to-infinity connection condition, $C_+=0$, evaluated on the radiative and bound sheets, respectively. Within this single spectral formulation, ordinary QNMs, quasi-resonant endpoints, and QBS towers can be followed consistently, with agreement against independent benchmarks and numerical stability maintained down to $-\operatorname{Im}(M\omega)=3\times10^{-7}$ in the quasi-resonant regime.

The two spectral sheets reveal distinct routes to long-lived massive behavior. On the radiative sheet, increasing the scalar mass drives QNM branches toward quasi-resonant endpoints whose critical masses depend nontrivially on angular momentum and overtone number. On the bound sheet, QBS towers accumulate toward the asymptotic threshold $\mu\sqrt{A}$ from below, while increasing angular momentum strongly suppresses the damping and produces extremely long-lived states. The same global connection problem therefore organizes two different mechanisms: weak damping along the analytically continued radiative branch and massive confinement with weak horizon leakage.

The parameter atlas and the polynomiality test add two complementary conclusions. Over the sampled nonextremal $(K,e)$ domain, increasing either Skyrme parameter lowers the quasi-resonant critical mass of the tracked $(\ell,n)=(2,0)$ branch, while increasing the damping of the representative $(\ell,k)=(2,0)$ QBS at fixed $M\mu=0.3$; its lifetime changes by a factor of about $53$ across the grid. Separately, $\mathcal P\subsetneq\mathcal G_{\rm QBS}$ shows that complete Heun polynomiality can select special quasibound states but is not the general quantization mechanism. Local algebraic termination must therefore remain distinct from the global endpoint condition defining the physical spectrum.

These conclusions apply to a test massive scalar on the nonextremal static Einstein--Skyrme background. Natural extensions include coupled gravitational--Skyrme perturbations, the approach to extremality, broader modal and parameter domains, fields of different spin, and the application of the same global connection strategy to other black-hole backgrounds for which the radial problem admits an analogous asymptotic treatment. The global connection formulation thus organizes radiative, weak-damping, and bound spectra while keeping exact local solvability distinct from physical spectral admissibility.

\begin{acknowledgments}
We thank the anonymous referee for the careful reading of the manuscript and for constructive comments that helped improve the presentation. This work was supported in part by means of funds provided by CNPq, Brazil, Grant Nos. 308172/2023-0 and CNPq/Universal/420896/2025-2, FAPEMA and CAPES (Finance Code 001).
\end{acknowledgments}

\bibliography{mybibfile2020}

\end{document}